\documentclass[11pt,a4paper]{article}

\usepackage[T1]{fontenc}
\usepackage[latin9]{inputenc}

\usepackage{geometry}
\usepackage{amsmath}
\usepackage{amsfonts}
\usepackage{amssymb}
\usepackage{mathrsfs}
\usepackage{epsfig}
\usepackage{comment}
\usepackage{hyperref}

\newcommand{\CP}{\mathop{\textrm{CP}}}

\newcommand{\mm}{{\mathfrak{m}}}

\newcommand{\al}{\alpha}

\newcommand{\ltl}{{\log\tfrac{2}{\ell}}}

\newcommand{\intinf}{\mathop{\int\limits_{-\infty}^\infty}}

\begin{document}

\numberwithin{equation}{section}
\setlength{\unitlength}{.8mm}
% --------------------------------------------------
% Title
% --------------------------------------------------

\title{\Large\bf Integrable formulation of three-point couplings in minimal models: 
the ${\cal M}_{5,6}$ tetracritical Ising CFT}

\vspace{2.5cm}
\bigskip 

\author{
\'Arp\'ad Heged\H us$^{a}$\thanks{e-mail: {\tt hegedus.arpad@wigner.hu}},\ \ 
Apor Roth$^{a,b}$\thanks{e-mail: {\tt apor.roth@wigner.hu}}
\\[2mm]
\small
${}^{a}$ HUN-REN Wigner Research Centre for Physics\\
\small H-1525 Budapest 114, P.O.B. 49, Hungary\\
\small
${}^{b}$ Roland E\"otv\"os University, Department for Theoretical Physics\\
\small 1117 Budapest, P\'azm\'any P\'eter s\'et\'any 1/A, Hungary
}

\date{}

\bigskip

\vspace{1.1cm}

%\begin{document}

%\numberwithin{equation}{section}
%\setlength{\unitlength}{.8mm}

\maketitle

\begin{abstract}
We study the computation of a class of three-point couplings, or equivalently 
operator product expansion (OPE) coefficients, in Virasoro minimal models using integrability techniques. The
three-point couplings of interest are those involving two identical operators,
as these can be obtained from the ultraviolet (UV) limit of finite-volume
expectation values, which can be computed within the framework of integrability.
In this framework, the three-point couplings are expressed in terms of solutions
of kink nonlinear integral equations (NLIEs) describing the finite-volume
spectral problem of the corresponding conformal field theory (CFT). We consider
the diagonal unitary minimal model ${\cal M}_{5,6}$, corresponding to the tetracritical Ising CFT, 
and develop an
integrable formulation for a class of ratios of its three-point couplings involving
two identical operators. Our approach applies to Virasoro minimal models with an $A$-type
modular invariant partition function. Our formulas are validated through
high-precision numerical comparisons with the well-known analytical results
obtained using the Virasoro algebra and null-vector decoupling conditions in minimal CFTs.
\end{abstract}

\vfill{}
\pagebreak{}

% ==================================================
% Main text
% ==================================================

\section{Introduction} \label{intro}

Understanding conformal field theories requires determining a small set of universal quantities that characterize their operator content and correlation functions. In particular, the scaling dimensions and three-point structure constants provide the basic conformal data from which, in principle, all correlation functions can be reconstructed. 
While a variety of sophisticated methods have been developed to extract CFT data, 
obtaining exact results remains difficult in general. In two dimensions, the infinite-dimensional Virasoro symmetry \cite{Belavin:1984vu} provides strong analytic control, whereas in higher dimensions the conformal bootstrap has become a powerful framework for constraining CFT data \cite{Poland:2022qrs,Poland:2018epd}.

Integrability offers a complementary route in theories possessing the appropriate structures. Its most prominent higher-dimensional application is found in planar gauge theories related by the AdS/CFT correspondence \cite{Maldacena:1997re}, where integrability has led to a detailed understanding of the spectral problem \cite{Beisert:2010jr,Gromov:2009tv,Gromov:2013pga,Gromov:2014caa}. Although substantial progress has also been made in the calculation of three-point functions \cite{Basso:2015zoa}, these quantities remain considerably more difficult to determine than the spectrum. 

Since, in the context of the AdS$_5$/CFT$_4$ spectral problem, techniques originating from two-dimensional integrable quantum field theory have repeatedly provided important conceptual guidance for the development of methods used to determine the spectrum, it is natural to ask whether integrability might play a similar role in the study of three-point functions. In particular, one may ask whether, in two-dimensional CFTs with integrable structures, three-point couplings can be expressed directly in terms of the functions underlying the integrable description of the spectrum. Besides providing exact information on CFT data, such constructions may also offer useful insight into the broader role of integrability in conformal theories and its possible connections to the AdS/CFT correspondence.  

The idea of expressing CFT three-point couplings directly in terms of integrability data was initiated in \cite{Bajnok:2022ucr}, where the Lee--Yang and three-state Potts models were investigated. 
It was proposed to determine three-point couplings from the ultraviolet (UV) limit of 
finite-volume matrix elements of the fields of the theory. 
The analysis focused on a particular class of three-point couplings involving two identical operators and a third operator identified with the perturbing field responsible for a massive integrable deformation of the CFT. More specifically, three-point couplings of the form $C_{{\cal O}\Phi{\cal O}}$ were considered, where ${\cal O}$ is the repeated operator and $\Phi$ is the perturbing field.\footnote{The special case ${\cal O}=\Phi$ was also included.} These three-point couplings were obtained from the ultraviolet behaviour of finite-volume energies of the corresponding excited states, so that only the spectral problem of the massive theory had to be solved.

This approach was substantially extended in \cite{enjhep} to a broader class of operators in the ultraviolet limit of the sine-Gordon model. The construction is based on the framework of \cite{Jimbo:2010jv}, where finite-volume expectation values{\footnote{Or in other words: diagonal matrix elements.}} can, in principle, be reconstructed from the integrable description of the spectrum using the fermionic basis \cite{Boos:2007wv,Boos:2006mq,Boos:2008rh,Jimbo:2008kn,Boos:2010qii}. In this formulation, expectation values are determined by a finite set of entries of the infinite matrix $\omega_{2k-1,1-2j}(\alpha)$, whose ultraviolet expansion contains the relevant conformal data.

In \cite{enjhep}, the first two nontrivial coefficients in the ultraviolet expansion of the $\omega$ matrix were determined. This led to an integrability-based expression for the leading ultraviolet behaviour of a restricted class of vacuum expectation value ratios, including $\frac{\langle\Phi_{\alpha+2\frac{1-\nu}{\nu}}\rangle}{\langle\Phi_{\alpha}\rangle}$ and $\langle\Phi_{4\frac{1-\nu}{\nu}}\rangle$ in the sine-Gordon model.\footnote{For the definition of these operators, see Section~\ref{3}.} It was also recognized that obtaining the 
leading UV behaviour of the general ratio 
$\frac{\langle\Phi_{\alpha+2m\frac{1-\nu}{\nu}}\rangle}{\langle\Phi_{\alpha}\rangle}, $ for generic $ m\in\mathbb{N},$
would require an analysis of the ultraviolet expansion of the $\omega_{2k-1,1-2j}(\alpha)$ matrix to all orders.

This analysis was performed in \cite{ujabb}, where the contributions relevant at each order of the ultraviolet expansion of the $\omega$ matrix were systematically identified. This led to a closed-form expression for the leading ultraviolet behaviour of the general ratio
\begin{equation}\label{one}
\frac{\langle\Phi_{\alpha+2m\frac{1-\nu}{\nu}}\rangle}{\langle\Phi_{\alpha}\rangle},
\end{equation}
valid for arbitrary values of the coupling constant and all $m\in\mathbb{N}$. The resulting expression is written entirely in terms of kink functions, which encode the integrable description of the ultraviolet spectrum of the model.

The purpose of this paper is to show that the integrability-based framework developed in \cite{ujabb} for computing conformal three-point couplings in complex Liouville CFT can also be used to describe three-point couplings in Virasoro minimal models with an $A$-type modular invariant partition function.
As a concrete application, we consider the $A$-modular invariant realization of the ${\cal M}_{5,6}$ conformal field theory, the tetracritical Ising CFT. This model provides a particularly suitable testing ground for the approach: while it is among the simplest nontrivial Virasoro minimal models, its operator content is sufficiently rich to allow for the computation of several nontrivial three-point couplings within the integrability framework of \cite{ujabb}.

%In carrying out this program, we identify and normalize the relevant minimal-model fields, resolve the singular behaviour arising from the special plateau values appearing in the kink NLIE description, and extend the results of \cite{ujabb} to negative values of the parameter $m$ appearing in (\ref{one})  (see Appendix \ref{appD}).
%The results presented in this paper extend the integrability-based approach of \cite{ujabb} and establish its applicability to the computation of three-point structure constants in Virasoro minimal models.

In carrying out this program, we identify the relevant minimal-model fields and rewrite the corresponding formulas of \cite{ujabb} in the standard CFT normalization, resolve the singular behaviour arising from the special plateau values appearing in the kink NLIE description, and extend the results of \cite{ujabb} to negative values of the parameter $m$ appearing in (\ref{one}) (see Appendix \ref{appB}). Together, these developments extend the integrability-based framework of \cite{ujabb} and establish its applicability to the computation of three-point structure constants in Virasoro minimal models.

%This paper thus provides an explicit application of the formalism of \cite{ujabb} to the computation of CFT three-point structure constants in a nontrivial Virasoro minimal model.

The structure of the paper is as follows.

In Section~\ref{2}, we review the connection between finite-volume matrix elements and three-point couplings in conformal field theory. In Section~\ref{3}, we summarize the key results on the integrability-based formulation of finite-volume expectation values of local operators in the sine-Gordon model. Section~\ref{4} presents the leading-order ultraviolet formulas for finite-volume expectation values obtained from integrability in \cite{ujabb}. In Section~\ref{5}, we review how the kink nonlinear integral equations (NLIE) describe the spectrum of unitary Virasoro minimal models. In Section~\ref{6}, we review the main results for the Virasoro minimal models that are relevant for the subsequent analysis. In Section~\ref{7}, we specialize these results to the tetracritical Ising  CFT and discuss the class of three-point couplings that can be computed within our integrability-based framework. In Section~\ref{8}, we calculate the three-point couplings of the $A$-modular invariant ${\cal M}_{5,6}$ CFT that are accessible within the expectation-value-based integrability framework. Finally, the paper concludes with a summary and discussion in Section~\ref{9}.

The paper also contains four appendices. In Appendix~\ref{appA}, we derive the large-argument expansion of the principal integral kernel and present its closed analytic form for the ${\cal M}_{5,6}$ CFT. In Appendix~\ref{appB}, we collect the integrability-based expectation-value formulas valid for certain negative values of the parameter $m$. In Appendix \ref{appC}, we discuss the proper treatment of some $\pm i \, 0$ prescriptions. Finally, Appendix~\ref{appD} contains tables of high-precision numerical data that serve to validate our integrability-based formulas for the three-point couplings of the tetracritical Ising  CFT.

\section{Conformal data and finite size effects} \label{2}

Following the idea of \cite{Bajnok:2022ucr}, our approach to determining the conformal data of a CFT is to place the theory in finite volume, or equivalently, to define it on a cylinder of circumference $L$, and study the small-volume behaviour of the matrix elements of operators in the theory.
In finite volume, the energy spectrum of a CFT is entirely determined by the scaling dimensions and the central charge of the model. Thanks to the state-operator correspondence, each energy level can be associated with a specific operator of the theory. The volume dependence of the energy level corresponding to an operator ${\cal O}$ is fully determined by its conformal dimensions:
\begin{equation} \label{EcftO}
\begin{split}
E_{\cal O}(L)=\frac{2 \, \pi}{L} \left( \Delta_+^{\cal O} +\Delta_-^{\cal O} -\frac{c}{12} \right),
\end{split}
\end{equation}
where $\Delta_\pm^{\cal O}$ denote the left- and right-moving conformal dimensions of ${\cal O}$, and $c$ is the central charge of the CFT.

In finite volume, the matrix elements of local fields provide access to the 3-point couplings of the theory through
\begin{equation} \label{cftexpL}
\begin{split}
\langle {\cal O}_1 | {\cal O}  | {\cal O}_2 \rangle=\left( \frac{2 \, \pi}{L} \right)^{\Delta_+^{\cal O} +\Delta_-^{\cal O}} 
C_{{\cal O}_1 {\cal O} {\cal O}_2}.
\end{split}
\end{equation}
Unlike scaling dimensions, 3-point couplings depend on the normalization of the operators. In an arbitrary normalization, the coefficient appearing in the two-point function encodes the normalization freedom of the operators. Namely, in the plane characterized by the complex 
coordinates $(z,\bar{z})$, the 2-point function of a spinless operator takes the form:
\begin{equation} \label{2ptfunc}
\begin{split}
\langle {\cal O}(z,\bar{z}) {\cal O}(0)\rangle=\frac{C^{(2)}_{\cal O}}{(z \, \bar{z})^{2 \, \Delta_{\cal O}}}, \qquad 
\Delta_{\cal O}=\Delta_\pm^{\cal O},
\end{split}
\end{equation}
where the coefficient $C^{(2)}_{\cal O}$ encodes the normalization of the operator ${\cal O}.$
Although several normalization conventions are used in the literature, the most common is the canonical{\footnote{In the literature, it is also referred as standard CFT normalization.}} one, in which the operators are normalized such that the coefficient $C^{(2)}_{\cal O}$ is equal to $1$ in the 2-point function (\ref{2ptfunc}).

Denote by $\tilde{\cal O},$ the canonically normalized operator corresponding to an operator ${\cal O}$ with two-point function given in (\ref{2ptfunc}). 
Then they are related by:
\begin{equation} \label{canop}
\begin{split}
\tilde {\cal O}(z,\bar{z}) =\frac{{\cal O}(z,\bar{z})}{\sqrt{C^{(2)}_{\cal O}}}, 
\end{split}
\end{equation}
which gives the following 2-point function for the canonically normalized operators:
\begin{equation} \label{2ptfunc_can}
\begin{split}
\langle \tilde{\cal O}(z,\bar{z}) \tilde{\cal O}(0)\rangle=\frac{1}{(z \bar{z})^{2 \, \Delta_{\tilde{{\cal O}}}}}, \qquad 
\Delta_{\tilde{\cal O}}=\Delta_\pm^{\tilde{\cal O}}=\Delta_\pm^{{\cal O}},
\end{split}
\end{equation}
and the following relation between the 3-point couplings:
\begin{equation} \label{3ptrel}
\begin{split}
C_{\tilde{\cal O}_1 \tilde{\cal O} \tilde{\cal O}_2}=\frac{C_{{\cal O}_1 {\cal O} {\cal O}_2}}
{\sqrt{C^{(2)}_{{\cal O}_1} C^{(2)}_{\cal O} C^{(2)}_{{\cal O}_2}}}.
\end{split}
\end{equation}
In the canonical normalization, the 3-point coupling is symmetric under permutations of the operators and coincides with the operator product expansion (OPE) coefficient:
\begin{equation} \label{3ptOPE}
\begin{split}
C_{\tilde{\cal O}_1 \tilde{\cal O}_2 \tilde{\cal O}}=C_{\tilde{\cal O}_1 \tilde{\cal O}_2}^{ \tilde{\cal O}},
\end{split}
\end{equation}
where the OPE of the canonical fields is formally written as:
\begin{equation} \label{canOPE}
\begin{split}
\tilde{\cal O}_1 \cdot \tilde{\cal O}_2 =\sum_{\tilde{\cal O}}
C_{\tilde{\cal O}_1 \tilde{\cal O}_2 }^{ \tilde{\cal O}} \, [ \tilde{\cal O}],
\end{split}
\end{equation}
where $[ \tilde{\cal O}]$ denotes the conformal family of $\tilde{\cal O}$.

In this work, motivated by the considerations detailed in the introduction, we aim to provide an integrability-based description of the three-point couplings $C_{\tilde{\cal O}_1 \tilde{\cal O}_1 \tilde{\cal O}}$ with two coinciding operators in the ${\cal M}_{5,6}$ unitary minimal model with A-type modular invariant partition function.
This is achieved by calculating the UV limit of finite-volume expectation values of operators in the massive perturbation of the CFT corresponding to an appropriate restriction of the sine-Gordon theory. In this setting, an integrable formulation of finite-volume expectation values is available through the fermionic basis 
in the sine-Gordon model \cite{Jimbo:2010jv}, and the leading UV formulas have been conjectured in \cite{enjhep} and \cite{ujabb}.

\section{Finite volume expectation values in the sine-Gordon model} \label{3}

In this section, we review the main results and formulas for the integrability-based determination of finite-volume expectation values in the sine-Gordon model \cite{Jimbo:2010jv}.

In our convention, the Euclidean action of the sine-Gordon model is given by:
\begin{equation} \label{LSG}
\begin{split}
{\cal A}_{SG}=\int \bigg\{ \frac{1}{4 \pi} \partial_z \varphi(z,\bar{z}) \, \partial_{\bar{z}} \varphi(z,\bar{z})
-\frac{2 {\bf \mu}^2}{\sin \pi \beta^2} \cos(\beta \, \varphi(z,\bar{z})) \bigg\} \, \frac{i \, dz \wedge d\bar{z}}{2},
\end{split}
\end{equation}
where $z=x+i \, y$ and $\bar{z}=x-i \, y$ denote the Euclidean space-time coordinates.

For the study of finite-volume expectation values, it is useful to treat the model as a perturbed complex Liouville CFT \cite{Jimbo:2010jv}:
\begin{equation} \label{PCLT}
\begin{split}
{\cal A}_{SG}={\cal A}_{L}- \frac{{\bf \mu}^2}{\sin \pi \beta^2} \int e^{i \, \beta \, \varphi(z,\bar{z})} \frac{i \, dz \wedge d\bar{z}}{2},
\end{split}
\end{equation}
where ${\cal A}_L$ denotes the action of the unperturbed CFT:
\begin{equation} \label{AL}
\begin{split}
{\cal A}_{L}=\int \bigg\{ \frac{1}{4 \pi} \partial_z \varphi(z,\bar{z}) \, \partial_{\bar{z}} \varphi(z,\bar{z})
-\frac{ {\bf \mu}^2}{\sin \pi \beta^2} e^{-i \, \beta \, \varphi(z,\bar{z})} \bigg\} \, \frac{i \, dz \wedge d\bar{z}}{2}.
\end{split}
\end{equation}

The central charge of this CFT is
\begin{equation} \label{centLiou}
\begin{split}
c_L=1-6 \frac{\nu^2}{1-\nu}, \qquad \nu=1-\beta^2,
\end{split}
\end{equation}
and its primary fields are parameterized by a continuous real parameter $\alpha$:
\begin{equation} \label{primLiou}
\begin{split}
\Phi_\alpha(z,\bar{z})=e^{\tfrac{i\, \alpha \beta \nu}{2 (1-\nu)} \, \varphi(z,\bar{z})},
\end{split}
\end{equation}
with scaling dimensions $2 \Delta_\alpha$, where
\begin{equation} \label{Dalfa}
\begin{split}
\Delta_\alpha=\frac{\nu^2}{4(1-\nu)} \alpha \, (\alpha-2).
\end{split}
\end{equation}
To apply the formalism and results of \cite{Jimbo:2010jv}, we adopt the same normalization for the fields $\Phi_\alpha$. This normalization is not the canonical one and is specified by the following leading UV behaviour of the two-point function:
\begin{equation} \label{Snorm}
\begin{split}
\langle \Phi_\alpha(z,\bar{z}) \Phi_\alpha(0) \rangle\stackrel{z,\bar{z} \to 0}{=}\frac{C^{(2)}_{\al \al}}{(z \, \bar{z})^{2 \, \Delta_\al}}+
\dots,
\end{split}
\end{equation}
where
\begin{equation} \label{SC2}
\begin{split}
C^{(2)}_{\al \al}=\frac{\gamma(\nu\, \al+1-\nu) \, \gamma(\tfrac{1-2\, \nu}{1-\nu})}{\gamma(\tfrac{\nu \, \al+1-2 \nu}{1-\nu})  \, \gamma(1-\nu) } \, \big( \mu \, \Gamma(\nu-1)\big)^{\tfrac{2\, \nu}{1-\nu} \al},  
\qquad \mbox{with} \quad  \gamma(x)=\frac{\Gamma(x)}{\Gamma(1-x)}.
\end{split}
\end{equation}
Then, the canonically normalized fields $\tilde{\Phi}_\alpha(z,\bar{z})$ are related to them by (\ref{canop}):
\begin{equation} \label{Cannorm}
\begin{split}
\tilde{\Phi}_\alpha(z,\bar{z})=\frac{1}{\sqrt{C^{(2)}_{\al \al}}} \, {\Phi}_\alpha(z,\bar{z}), \qquad  
\qquad \langle \tilde{\Phi}_\alpha(z,\bar{z}) \tilde{\Phi}_\alpha(0) \rangle\stackrel{z,\bar{z} \to 0}{=}\frac{1}{(z \, \bar{z})^{2 \, \Delta_\al}}+\dots.
\end{split}
\end{equation}
In this section, following \cite{Jimbo:2010jv}, we restrict our attention to the fundamental range $0 \leq \alpha < 2$. Extensions to a wider range of $\alpha$ can be obtained by an appropriate analytic continuation.

The primary fields (\ref{primLiou}), together with their descendants, form a complete basis in the space of operators of the theory. Exploiting the fermionic basis, it was demonstrated in \cite{Jimbo:2010jv} that specific ratios of expectation values of these fields can be expressed in terms of a single function $\omega(\lambda,\mu|\alpha)$. More precisely, the expectation values are determined by a finite set of coefficients arising in the asymptotic expansions of $\omega(\lambda,\mu|\alpha)$ as $\lambda,\mu \to \pm \infty$:
\begin{equation} \label{ommatr}
\begin{split}
\omega(\mu,\lambda|\alpha)\!=\!\!\!\sum\limits_{j,k=1}^{\infty} \!\!e^{-\epsilon_1 \mu \tfrac{2k-1}{\nu}} e^{-\epsilon_2 \lambda \tfrac{2j-1}{\nu}} 
\omega_{\epsilon_1 (2k-1),\epsilon_2(2j-1)}(\alpha),
\quad \! \epsilon_{1,2}\!=\!\pm, \quad \epsilon_1 \, \mu \!\to \!\infty, \quad \!
\epsilon_2 \, \lambda \! \to \! \infty.
\end{split}
\end{equation}
The coefficients define an infinite matrix $\omega_{2k-1,1-2j}(\alpha), \, j,k\in \mathbb{Z}.$ Its matrix elements determine an interesting class of ratios of  expectation values of local fields in the theory \cite{Jimbo:2010jv}.
In this paper, for simplicity, we consider only the case of vacuum expectation values, noting that,  
with appropriate modifications \cite{Hegedus:2019rju}, the description of expectation values with respect to any 
state of the model is also possible.

The formulas determining these finite-volume vacuum expectation-value ratios, in the normalization (\ref{Snorm}) used in \cite{Jimbo:2010jv} and in the canonical normalization (\ref{Cannorm}), respectively, take the following form:
\begin{equation}  \label{primVEV}
\begin{split}
\frac{\langle  \Phi_{\alpha+2 \,m\, \tfrac{1-\nu}{\nu}}(0) \rangle}{\langle  \Phi_{\alpha}(0) \rangle}=
\mu^{2 \, m \alpha-2 \, m^2\,(1-\tfrac{1}{\nu})}\, C_m(\alpha) \, \underset{1 \leq j,k \leq m }{\mbox{det}} \, \Omega_{kj}(\alpha), \qquad m=1,2,\dots \\
\frac{\langle  \tilde{\Phi}_{\alpha+2 \,m\, \tfrac{1-\nu}{\nu}}(0) \rangle}{\langle  \tilde{\Phi}_{\alpha}(0) \rangle}=
\mu^{2 \, m \alpha-2 \, m^2\,(1-\tfrac{1}{\nu})-2\, m}\, \tilde{C}_m(\alpha) \, \underset{1 \leq j,k \leq m }{\mbox{det}} \, \Omega_{kj}(\alpha), \qquad m=1,2,\dots
\end{split}
\end{equation}
where $C_m(\alpha)$ is given by
\begin{equation} \label{Cm}
\begin{split}
C_m(\alpha)=\prod\limits_{j=0}^{m-1} C_1(\alpha+2j\tfrac{1-\nu}{\nu}), \qquad
\tilde{C}_m(\alpha)=\prod\limits_{j=0}^{m-1} \tilde{C}_1(\alpha+2j\tfrac{1-\nu}{\nu}),
\end{split}
\end{equation}
with
\begin{equation} \label{C1}
\begin{split}
&C_1(\alpha)=i \, \nu \Gamma(\nu)^{4 x(\alpha)}\, \frac{\Gamma(-2 \nu x(\alpha))}{\Gamma(2 \nu x(\alpha))}\, \frac{\Gamma(x(\alpha))}{\Gamma(x(\alpha)+1/2)} \,
\frac{\Gamma(-x(\alpha)+1/2)}{\Gamma(-x(\alpha))} \cot(\pi x(\alpha)), \\
&\tilde{C}_1(\alpha)
= \frac{C_1(\alpha)}{\Gamma(\nu-1)^2}
\sqrt{\frac{\gamma(2\nu x(\alpha))}
{\gamma(2\nu x(\alpha)+2-2\nu)}\frac{
\gamma(\tfrac{2\nu x(\alpha)+2-3\nu}{1-\nu})}
{\gamma(\tfrac{2\nu x(\alpha)-\nu}{1-\nu})}}, \\
&\text{and} \qquad x(\alpha)=\frac{\alpha}{2}+\frac{1-\nu}{2 \nu}.
\end{split}
\end{equation}
The elements of the matrix $\Omega_{kj}(\alpha)$ are expressed in terms of $\omega_{2k-1,1-2j}(\alpha)$ as
\begin{equation}  \label{OM}
\begin{split}
\Omega_{kj}(\alpha)=\omega_{2k-1,1-2j}(\alpha)+\frac{i}{\nu} \, \delta_{j,k}\, 
\cot\left[ \frac{\pi}{2 \nu} (2k-1+\nu \, \alpha)\right], \qquad j,k=1,...,m.
\end{split}
\end{equation}
The parameter $\mu$ appearing in (\ref{primVEV}) is precisely the coupling constant in the sine-Gordon action (\ref{LSG}). It is related to the soliton mass ${\cal M}$ via \cite{Zamolodchikov:1995xk}:
\begin{equation} \label{muM}
\begin{split}
\mu={\cal M}^\nu \, \Pi(\nu)^\nu, \qquad \text{where} \qquad 
\Pi(\nu)=\frac{\sqrt{\pi}}{2} \frac{\Gamma\left(\tfrac{1}{2 \nu}\right)}{\Gamma\left(\tfrac{1-\nu}{2 \nu}\right)} \, \Gamma\left( \nu \right)^{-\tfrac{1}{\nu}}.
\end{split}
\end{equation}
The only quantity that remains to be defined is the matrix $\omega$. The full volume dependence of the expectation-value ratios in (\ref{primVEV}) is encoded in its matrix elements $\omega_{2k-1,1-2j}(\alpha)$.

As in \cite{enjhep}, we first remove some trivial constant factors from the original definition of \cite{Jimbo:2010jv}:
\begin{equation}  \label{omtom}
\begin{split}
\omega_{2k-1,1-2j}(\alpha)=\frac{i}{\pi \, \nu}\, \tilde{\omega}_{2k-1,1-2j}(\alpha), \qquad j,k \in \mathbb{Z},
\end{split}
\end{equation}
so that the nontrivial volume dependence is encoded entirely in $\tilde{\omega}_{2k-1,1-2j}(\alpha)$.
It is defined through an integral representation involving functions that arise in the integrable description
of the finite-volume ground-state energy \cite{Jimbo:2010jv}:
\begin{equation} \label{omegatilde}
\begin{split}
\tilde{\omega}_{2k-1,1-2j}(\alpha)=\int\limits_{-\infty}^\infty dx \, e^{(2k-1)x} \, {\mathfrak m}(x) \, {\cal G}^{(\alpha)}_{1-2j}(x), 
\qquad j,k\in \mathbb{Z}.%= 1, 2,\dots
\end{split}
\end{equation}
Here, ${\mathfrak m}(x)$ is a measure constructed from the counting function $Z(x)$ of the nonlinear integral equation (NLIE) (\ref{DDV}), which governs the finite-volume ground-state energy:
\begin{equation} \label{m}
\begin{split}
{\mathfrak m}(x)\equiv{\mathfrak m}[Z(x)]={\cal L}_+[Z(x+i\, 0)]+{\cal L}_-[Z(x-i\, 0)], \qquad \text{with} \qquad
{\cal L}_\pm[Z]=\frac{e^{\pm i \, Z}}{1+e^{\pm i \, Z}}.
\end{split}
\end{equation}
The functions ${\cal G}_{1-2j}^{(\alpha)}(x)$ satisfy the following linear integral equation:
\begin{equation} \label{G1m2j}
\begin{split}
{\cal G}^{(\alpha)}_{1-2j}(x)-\int\limits_{-\infty}^\infty dy \, G_{\alpha}(x-y) \, {\mathfrak m}(y) \, {\cal G}^{(\alpha)}_{1-2j}(y)=e^{(1-2j)x}, \qquad j\in \mathbb{Z},
\end{split}
\end{equation}
where $G_{\alpha}(x)$ denotes the deformed kernel of the NLIE\footnote{Its relation to $R(\lambda|\alpha)$ in \cite{Jimbo:2010jv} is $G_{\alpha}(x)=-\nu \, R(\nu , x|\alpha)$ with $\nu=1/(p+1)$.}. It is defined by the Fourier transform
\begin{equation} \label{Galpha}
\begin{split}
G_{\alpha}(x)=\int\limits_{-\infty}^\infty \frac{d\omega}{2 \pi} \, \tilde{G}_{\alpha}(\omega) \, e^{i \, \omega \, x}, \qquad 
\text{with} \qquad 
\tilde{G}_{\alpha}(\omega)=\frac{ \sinh\left(\tfrac{\pi \omega (p-1)}{2}+i \tfrac{\pi \, \alpha}{2}\right) }
{2 \, \cosh\left(\tfrac{\pi \omega}{2}\right) \, \sinh\left(\tfrac{\pi \omega p}{2}+i \tfrac{\pi \, \alpha}{2}\right)},
\end{split}
\end{equation}
where $p$ is defined from $\nu$ by (\ref{pnu}). 
The Fourier representation of the kernel is valid only for $0<\al<2$.
In the specific case of the ${\cal M}_{5,6}$ CFT, which is the primary interest of this paper, we use the exact analytical form of $G_\al(x)$, which is valid for arbitrary values of the parameter $\al.$
It is given by formula (\ref{Galp5}) in appendix \ref{appA}.

Following some commonly used NLIE conventions \cite{Feverati:1998dt,Feverati:1998uz,Feverati:1999sr,Feverati:2000xa}, we introduce $p$ as an alternative parameterization of $\nu$:
\begin{equation} \label{pnu}
\begin{split}
\nu=\frac{1}{1+p}, \qquad p=\frac{1}{\nu}-1.
\end{split}
\end{equation}
In this parameterization, $0\!<\!p\!<\!1$ corresponds to the attractive regime, while 
$\!1\!\!<\!p\!<\!\!\infty\!$ describes
the repulsive regime. This parameterization is particularly useful when considering restrictions to the perturbed unitary minimal
models, because in these cases $p$ takes positive integer values corresponding to the
parameter $p$ of the minimal model ${\cal M}_{p,p+1}$.

The parameter $\alpha$ in (\ref{Galpha}) acts as a deformation parameter: setting $\alpha=0$ recovers the kernel of the original NLIE (\ref{DDV}), denoted simply by $G(x)$.

The counting function $Z(x)$ entering the measure (\ref{m}) is periodic with period $i \pi (p+1)$. In the fundamental strip $|\mathrm{Im}(x)|<\min(\pi,p \pi)$, it satisfies the nonlinear integral equation (NLIE) \cite{Destri:1992qk,Destri:1994bv}:
\begin{equation} \label{DDV}
\begin{split}
Z(x)=\ell \, \sinh x+\alpha_z+\frac{1}{i} \!\!\! \int\limits_{-\infty}^\infty dy  \left\{ G(x-y-i \, 0) \, L_+(y+i \, 0)-  G(x-y+i \, 0) \, L_-(y-i \, 0) \right\},
\end{split}
\end{equation}
where we have introduced the shorthand notations:
\begin{equation} \label{Lpmdef}
\begin{split}
L_\pm(x)=\log\left(1+e^{\pm i \, Z(x)} \right), \qquad \ell={\cal M} \, L,
\end{split}
\end{equation}
with ${\cal M}$ and $L$ denoting the infinite-volume soliton mass and the finite spatial volume, respectively.

The counting function $Z(x)$ plays a central role in the integrable formulation of the spectral problem, as it allows the finite-volume ground-state energy of the sine-Gordon model to be computed as:
\footnote{For the extension to the full spectrum, see \cite{Fioravanti:1996rz,Feverati:1998dt,Feverati:1998uz,Feverati:2000xa}.}
\begin{equation} \label{E0}
E_0(L)=-\frac{\cal M}{2 \, \pi \, i}\, \int\limits_{-\infty}^\infty \!\! dx \, \sinh x \, \log \frac{1+e^{i \, Z(x+i\, 0)}}{1+e^{-i \, Z(x-i\, 0)}}.
\end{equation}

We also include a twist parameter $\alpha_z$ in the NLIE (\ref{DDV}), which allows us to describe vacuum states of twisted sine-Gordon theories \cite{Fioravanti:1996rz,Feverati:1999sr,Feverati:2000xa}.
In \cite{ujabb}, this parameter was used to describe different states in the underlying complex Liouville
CFT. Here, we use it to describe vacuum states arising in the restrictions of the sine-Gordon model to
minimal models perturbed by the operator $\Phi_{1,3}$.

To avoid confusion, it is important to emphasize the distinct roles of the two deformation parameters. The parameter $\alpha$ characterizes the operator whose vacuum expectation value is being computed, whereas $\alpha_z$ characterizes the sandwiching state through the twist parameter in the NLIE governing its finite-volume energy.

In \cite{enjhep}, it was argued that, for a generic value of $p$, the quantity (\ref{omegatilde}) has the following UV expansion:
\begin{equation} \label{UVexpansion}
\begin{split}
\tilde{\omega}_{2k-1,1-2j}(\alpha)=\left(\frac{2}{\ell}\right)^{2(k+j-1)+\frac{2 (\alpha-2)}{p+1}} \, 
\sum\limits_{n=1}^\infty \tilde{\omega}_{2k-1,1-2j|n}^{(\alpha)}\, \left(\frac{\ell}{2}\right)^{\frac{4 (n-1)}{p+1}}, \quad 0<j,k, \quad 0 \leq \al.
\end{split}
\end{equation}
The expansion coefficients appearing in this expression are highly nontrivial in the integrable formulation and, in general, consist of many contributions. However, in \cite{ujabb}, at each order of the UV series (\ref{UVexpansion}), a simple but non-trivial subset of contributions was identified that provides the only contribution to the leading UV term of the expectation values of local fields (\ref{primVEV}) at the respective order. This observation leads to a remarkably simple and compact formula for the leading UV behaviour of the expectation values under consideration. We summarize this formula in the next section.

\section{The UV formula from integrability} \label{4}

In this section, we review the leading-order UV formula obtained from integrability in \cite{ujabb}
for ratios of expectation values of the form
${\langle \Phi_{\alpha+2 \,m\, \tfrac{1-\nu}{\nu}}(0) \rangle_\Delta}/
{\langle \Phi_{\alpha}(0) \rangle_\Delta}$,
where $\Delta$ denotes the conformal dimension characterizing the sandwiching state in the UV limit.
The formula takes the form
\begin{equation} \label{simVEVuv}
\begin{split}
\frac{\langle  \Phi_{\alpha+2 \,m\, \tfrac{1-\nu}{\nu}}(0) \rangle_{\Delta_{1+\kappa}}}{\langle  \Phi_{\alpha}(0) \rangle_{\Delta_{1+\kappa}}} &=
\left(\frac{2 \, \pi}{L} \right)^{2(\Delta_{\al+2 m (1-\nu)/\nu}-\Delta_{\al})} 
C_L(\alpha,m|1-\kappa,1+\kappa)  
(1+O(\ell^{4 \, \nu})), \quad \\
 m&=1,2,... 
\end{split}
\end{equation}
where $C_L(\alpha,m|1-\kappa,1+\kappa)$ denotes the ratio of three-point couplings
in complex Liouville CFT, defined as
\begin{equation} \label{3ptL}
\begin{split}
C_L(\alpha,m|1-\kappa,1+\kappa) = \, 
\frac{\langle \Phi_{1-\kappa}(-\infty) \Phi_{\alpha+2 \,m\, \tfrac{1-\nu}{\nu}}(0) \Phi_{1+\kappa}(\infty)\rangle_{CFT}}{\langle \Phi_{1-\kappa}(-\infty) \Phi_{\alpha}(0) \Phi_{1+\kappa}(\infty) \rangle_{CFT}},
\end{split}
\end{equation}
where the cylinder coordinates $z=-\infty, 0, +\infty$ correspond, under the conformal map $w=e^{-z}$,
to the standard insertion points $w=\infty, 1, 0$ on the Riemann sphere.

In view of (\ref{simVEVuv}), the leading-order UV formula for the expectation value implies
an integrability-based formula for the three-point function ratio (\ref{3ptL}).
For the purposes of this paper, we are interested in this quantity. Namely, the main result of
\cite{ujabb} expresses the complex Liouville three-point function ratio in terms of the functions
characterizing the integrable description of the spectrum in the UV limit as follows:
\begin{equation} \label{calC3res}
\begin{split}
C_L(\alpha,m|1-\kappa,1+\kappa)&=  {V}_m(\al|\mu,\nu) \,\, {\cal D}_{c|-}^{(m)}(\al,\al_z(\kappa)|\nu) \, \,
{\cal D}_{I|+}^{(m)}(\al,\al_z(\kappa)|\nu), 
\end{split}
\end{equation}
with
\begin{equation} \label{calC3resaux}
\begin{split}
V_m(\al|\mu,\nu)&=  \left(\tfrac{i \, \mu^{2}}{\pi \,\nu } \right)^m 
\left(\frac{\Pi(\nu)}{\pi} \right)^{2 \, m \, \nu \, (\alpha-1)-2 \, m^2\,(\nu-1)} 
 C_m(\alpha), \\
{\cal D}_{c|-}^{(m)}(\al,\al_z(\kappa)|\nu)&=\underset{1 \leq s,j \leq m }{\mbox{det}} \! c_s^{(-(2j-1),\al)}, \\
 {\cal D}_{I|+}^{(m)}(\al,\al_z(\kappa)|\nu)&=\underset{1 \leq n,k \leq m }{\mbox{det}} \! I_n^{(k)},
\end{split}
\end{equation}
where $\Delta_\al$, $C_m(\alpha)$ and $\Pi(\nu)$ are defined in (\ref{Dalfa}), (\ref{Cm}) and (\ref{muM}), respectively.
The function $\al_z(\kappa)$ is given by
\begin{equation} \label{alzkappa}
\al_z(\kappa)=\pi \frac{\nu}{1-\nu} \, \kappa. 
\end{equation}
The matrix elements $c_s^{(-(2j-1),\al)}$ are coefficients of the asymptotic expansion of the
function ${\cal G}_{-(2j-1)}^{(\al)(-)}(x)$:
\begin{equation} \label{scGmasy}
\begin{split}
{\cal G}_{-(2j-1)}^{(\alpha)(-)}(x)\,\, & \stackrel{x \to +\infty}{=}e^{\tfrac{\alpha \,x}{p+1}}\, \sum\limits_{n=1}^\infty c_n^{(-(2j-1),\alpha)} \, e^{-\tfrac{2 n x}{p+1}}.
\end{split}
\end{equation}
This function is defined as the solution of the linear integral equation
\begin{equation} \label{kinkmalpha}
\begin{split}
{\cal G}_{-(2j-1)}^{(\alpha)(-)}(x)
-\int\limits_{-\infty}^\infty \!\! dy \,
G_{\alpha}(x-y)\,
{\mathfrak m}_-(y)\,
{\cal G}_{-(2j-1)}^{(\alpha)(-)}(y)
=
e^{(1-2j)x},
\qquad j=1,2,\ldots
\end{split}
\end{equation}
where the integral measure (\ref{m}), ${\mathfrak m}_-(x)={\mathfrak m}[Z_-(x)]$, is determined by the
"-"-kink function solving the corresponding "-"-kink equation:
\begin{equation} \label{kinksolm}
\begin{split}
Z_-(x)&=- e^{-x}+\alpha_z+\frac{1}{i} \!\!\! \int\limits_{-\infty}^\infty dy  
\left\{ G(x-y-i \, 0) \, L^{(-)}_+(y+i \, 0)
-  G(x-y+i \, 0) \, L^{(-)}_-(y-i \, 0) \right\}, \\
\text{with}& \qquad L^{(-)}_\pm(x)=\log\left(1+e^{\pm i \, Z_-(x)} \right).
\end{split}
\end{equation}

The matrix elements $I_n^{(k)}$ in (\ref{calC3res}) are defined from the constant part of the
$\ell \to 0$ expansion of the corresponding integrals as follows:
\begin{equation} \label{InkCP}
\begin{split}
I_{n}^{(k)}&=I_{n,0}^{(k)}+I_{n,1}^{(k)}, \\
I_{n,0}^{(k)}&=\CP\limits_{\ell \to 0} \int\limits_{-\log\tfrac{2}{\ell}}^\infty dx \,\, e^{\left(2k-1+\tfrac{\al}{p+1}
-\tfrac{2 n}{p+1} \right)\, x} \, {\mathfrak m}_+(x),  \\
I_{n,1}^{(k)}&=\CP\limits_{\ell \to 0} \int\limits_{-\log\tfrac{2}{\ell}}^\infty dx \,\, 
e^{\left(\tfrac{\al}{p+1}-\tfrac{2 n}{p+1} \right)\, x} \,
\left[ {\cal G}_{2k-1}^{(-\al)(+)}(x)-e^{(2k-1)x} \right]
({\mathfrak m}_+(x)-{\mathfrak m}_0^+).
\end{split}
\end{equation}
Here, the integrands are $\ell-$independent, with the $\ell-$dependence arising solely from the lower integration limit.   
The symbolic operator $\CP\limits_{\ell \to 0}$ denotes the extraction of the constant term
in the $\ell \to 0$ expansion of the corresponding integral. The function
${\cal G}_{+(2k-1)}^{(-\alpha)(+)}(x)$ in (\ref{InkCP}) is the solution of the linear integral equation
\begin{equation} \label{kinkpalpha}
\begin{split}
{\cal G}_{+(2k-1)}^{(-\alpha)(+)}(x)
-\int\limits_{-\infty}^\infty \!\! dy \,
G_{\alpha}(y-x)\,
{\mathfrak m}_+(y)\,
{\cal G}_{+(2k-1)}^{(-\alpha)(+)}(y)
=
e^{(2k-1)x},
\qquad k=1,2,\ldots
\end{split}
\end{equation}
where the kernel is the transpose of $G_\alpha(x)$, namely $G_\alpha(-x)$.
The function ${\mathfrak m}_+(x)={\mathfrak m}[Z_+(x)]$ is the integral measure (\ref{m}) determined by the
"+"-kink function solving the equation
\begin{equation} \label{kinksolp}
\begin{split}
Z_+(x)&=e^{x}+\alpha_z+\frac{1}{i} \!\!\! \int\limits_{-\infty}^\infty dy  
\left\{ G(x-y-i \, 0) \, L^{(+)}_+(y+i \, 0)
-  G(x-y+i \, 0) \, L^{(+)}_-(y-i \, 0) \right\}, \\
\text{with}& \qquad L^{(+)}_\pm(x)=\log\left(1+e^{\pm i \, Z_+(x)} \right).
\end{split}
\end{equation}
The constant value ${\mathfrak m}_0^+$ is defined as the constant term in the
$x \to -\infty$ expansion of ${\mathfrak m}_+(x)$:
\[
{\mathfrak m}_0^+=\CP\limits_{x \to -\infty} {\mathfrak m}_+(x).
\]

An important remark follows from the kink equations (\ref{kinksolm}) and (\ref{kinksolp}): the kink functions approach constant values at \(+\infty\) and \(-\infty\), respectively. In fact, these two constants are identical and are given by the so-called plateau constant:
\begin{equation} \label{Zpm0}
\begin{split}
Z_{\pm}(\mp \infty)=z_0.
\end{split}
\end{equation}
Consequently, the integral measures \(\mm_\pm(x)\) also approach constant values in their respective asymptotic regimes, provided that \(z_0\neq\pm\pi\). At these special values, however, the measures exhibit an exponential divergence $\mm_\pm(x) \stackrel{x \to \mp \infty}{\sim} e^{\mp \tfrac{2}{p+1} x}$, which we refer to as singular behaviour in the plateau regime. The divergence rate is determined by the \(i\pi(p+1)\) periodicity of the underlying functions. The same periodicity determines the asymptotic expansions of the kink functions:
\begin{equation} \label{kinkplat}
\begin{split}
Z_-(x)&\stackrel{x\to +\infty}{=}z_0+ \sum\limits_{n=1}^{\infty} c_n \, e^{-\tfrac{2 \,n\,  x}{p+1}},  \\
Z_+(x)&\stackrel{x \to -\infty}{=}z_0+ \sum\limits_{n=1}^{\infty} \tilde{c}_n \, e^{\tfrac{2 \, n\,  x}{p+1}},
\end{split}
\end{equation}
which, in turn, imply the following asymptotic expansions for the kink measures:
\begin{equation} \label{masympts}
\begin{split}
{\mathfrak m}_\pm(x)={\mathfrak m}[Z_\pm(x)] &\stackrel{x \to \mp \infty}{=}
\mm_{-1}^{\pm} \, e^{\mp \tfrac{2 \, x}{p+1}}+
{\mathfrak m}^{\pm}_0+\sum\limits_{n=1}^\infty \mm_n^{\pm} \, e^{\pm \tfrac{2 \, n \, x}{p+1}}, \\
\text{with} \quad &\mm_{-1}^{\pm}=0, \qquad \mm^\pm_0=\mm_0=\mm[z_0], \quad \text{if} \quad z_0\neq\pm\pi.
\end{split}
\end{equation}
Using (\ref{m}), the coefficients appearing in these expansions can be expressed in terms of the coefficients \(c_s\) and \(\tilde{c}_s\) introduced in (\ref{kinkplat}).  
In the singular cases, \(z_0=\pm\pi\), the exponentially divergent contribution requires special care in implementing the constant-part prescriptions 
in (\ref{InkCP}). 

Having clarified these asymptotic properties, we can now give an explicit integral representation of the constant-part prescriptions introduced in (\ref{InkCP}) \cite{ujabb}.
For $\al \geq 0$, they take the following form:
\begin{equation} \label{In0k}
\begin{split}
I_{n,0}^{(k)}&= \int\limits_{-\infty}^\infty dx \,\, e^{\left(2k-1+\tfrac{\al}{p+1}
-\tfrac{2 n}{p+1} \right)\, x} \, {\mathfrak m}_+^{reg(n,k|\al)}(x), \qquad \mbox{where:} \\
{\mathfrak m}_+^{reg(n,k|\al)}(x)&= {\mathfrak m}_+(x)-\!\!\!
\sum\limits_{s=-1}^{n_+-2} {\mathfrak m}^+_s \,\, e^{\tfrac{2 s}{p+1} \,x}- 
{\mathfrak m}^+_{n_+-1}\, S^{reg}(x)\,e^{\tfrac{2 (n_+-1)}{p+1} \,x} ,  \\
\end{split}
\end{equation}
where $n_+$ is a regularization cutoff defined as follows:
\begin{equation} \label{n_+}
\begin{split}
n_+=
\begin{cases}
n-n_{min}^{(k,\al)}-\delta_{z_0,\pm \pi}, \quad &\text{if} \quad 2k-1+\frac{\al}{p+1}-\frac{2\, n^{(k,\al)}_{min}}{p+1} > \frac{2}{p+1} \, \delta_{z_0,\pm \pi}, \\
n-n_{min}^{(k,\al)}+1-\delta_{z_0,\pm \pi}, \quad &\text{if} \quad 2k-1+\frac{\al}{p+1}-\frac{2\, n^{(k,\al)}_{min}}{p+1} = \frac{2}{p+1}\, \delta_{z_0,\pm \pi},  
\end{cases} 
\end{split}
\end{equation}
where: 
\begin{equation} \label{ncrit}
\begin{split}
n^{(k,\al)}_{min}&=\left[ \frac{(p+1)(2k-1)}{2}+\frac{\al}{2} -\delta_{z_0,\pm \pi}\right], \qquad 
\end{split}
\end{equation}
with $[..]$ denoting the integer part, and $\delta_{z_0,\pm \pi}$  being a Kronecker delta that equals one only if the plateau value $z_0$ corresponding to the kink solutions is equal to $\pm \pi$, and zero otherwise.  
The function $S^{reg}(x)$ is introduced to ensure the convergence of the integral 
at $+\infty,$ and is defined as follows:  
\begin{equation} \label{Sreg}
\begin{split}
S^{reg}(x)=
\begin{cases}  
1 \quad &\text{if} \quad 2k-1+\frac{\al}{p+1}-\frac{2\, n^{(k,\al)}_{min}}{p+1} > \frac{2}{p+1}\, \delta_{z_0,\pm \pi}, \\
\frac{1-\tanh(\rho \, x)}{2}, \qquad \rho>\frac{2}{p+1},  \quad &\text{if} \quad 2k-1+\frac{\al}{p+1}-\frac{2\, n^{(k,\al)}_{min}}{p+1} = \frac{2}{p+1}\, \delta_{z_0,\pm \pi},
\end{cases}
\end{split}
\end{equation}
where $\rho$ is an arbitrary positive real parameter with the constraint: $ \rho > \frac{2}{p+1}$.    
The other important regularized integral takes the following form: 
\begin{equation} \label{In1k}
\begin{split}
I_{n,1}^{(k)}=\int\limits_{-\infty}^\infty dx \,\, 
e^{\left(\tfrac{\al}{p+1}-\tfrac{2 n}{p+1} \right)\, x} \,
\left( {\cal G}_{2k-1}^{(-\al)(+)}(x)-e^{(2k-1)x} \right)
\left({\mathfrak m}_+(x)-\sum\limits_{s=-1}^{n-1} {\mathfrak m}_s^+ \, e^{\tfrac{2\, s}{p+1} \, x} \right).
\end{split}
\end{equation}
The technical subtleties involved in the precise evaluation of these expressions, in particular the role of the $\pm\, i\,0$ prescriptions, are discussed in appendix \ref{appC}.

\section{The kink NLIE and the spectrum of the UV CFT} \label{5}

In the previous section, we saw that the UV limit of the expectation values can be formulated
in terms of solutions of the kink NLIEs (\ref{kinksolm}), (\ref{kinksolp})
and certain linear equations (\ref{kinkmalpha}), (\ref{kinkpalpha}) defined from them.
In this section, we review how the kink functions describe the spectrum of the UV CFT of the theory.

As discussed earlier, the counting function $Z(x)$, which is the solution of the NLIE (\ref{DDV}),
determines the ground-state energy of the sine-Gordon model through the formula (\ref{E0}).
Consequently, the UV limit of the spectrum is determined by the UV behavior of the counting function.
Its leading-order qualitative behavior in the UV limit is well known
\cite{Destri:1994bv,Destri:1997yz,Feverati:1998dt,Feverati:1998uz}.
It can be described in terms of three different functions corresponding to three distinct regimes of $x$.
Namely,
\begin{equation}  \label{ZUV}
\begin{split}
Z(x) \, \simeq \left\{\begin{array}{ll} 
Z_+(x-\ltl) & \mbox{ for } \ltl \lesssim x, \\
z_0 & \mbox{ for } -\ltl \lesssim x \lesssim \ltl, \\
Z_-(x+\ltl) & \mbox{ for } x \lesssim-\ltl.
\end{array} \right.
\end{split}
\end{equation}
These three regimes can be combined into a single function \cite{Bajnok:2022ucr},
which we refer to as the asymptotic solution:
\begin{equation} \label{Zasdef}
\begin{split}
Z(x) \simeq Z_{as}(x)=Z_+(x-\ltl)+Z_-(x+\ltl)-z_0.
\end{split}
\end{equation}
In the central regime, $Z(x)$ is well approximated by a constant $z_0$, which is the $\ell \to 0$ limit
of the counting function:
\begin{equation} \label{z0def}
\begin{split}
z_0=\lim\limits_{\ell \to 0} Z(x).
\end{split}
\end{equation}
Following from (\ref{DDV}), it satisfies the so-called plateau equation \cite{Destri:1997yz}:
\begin{equation}  \label{plateq}
\begin{split}
z_0=\alpha_z+\frac{1}{i} \left( \intinf \! dx \, G(x) \right) \,
\left( \log\left( 1+e^{i  \, z_0} \right)-\log\left( 1+e^{-i \, z_0} \right) \right),
\end{split}
\end{equation}
which has a simple solution in the absence of special objects and multi-plateau structures \cite{Destri:1997yz,Feverati:1998dt,Feverati:1998uz,Feverati:1999sr,Feverati:2000xa}:
\begin{equation} \label{z0value}
\begin{split}
z_0=\frac{2\, p\, \alpha_z}{p+1}, \qquad -\pi<z_0\leq \pi.
\end{split}
\end{equation}

In the two outer regimes, the kink functions $Z_\pm(x)$ are defined as the corresponding scaling limits of $Z(x)$:
\begin{equation} \label{Zpmdef}
\begin{split}
Z_\pm(x)=\lim\limits_{\ell \to 0} Z(x\pm \ltl).
\end{split}
\end{equation}
They satisfy the kink NLIEs (\ref{kinksolm}) and (\ref{kinksolp}), respectively, and are connected through the constant plateau $z_0$ in the full counting function $Z(x)$, as described by (\ref{Zpm0}).

These functions play a central role in the integrable description of the CFT emerging in the UV limit of the sine-Gordon model. In particular, the spectral data of the CFT, encoded in the central charge $c$ and the chiral conformal dimensions $\Delta_\pm$, can be expressed in terms of the kink functions as
\begin{equation}  \label{EpmCFT}
\begin{split}
E_0^{CFT}(L)&=E_0^+(L)+E_0^-(L), \\
E_0^\pm(L)&=\frac{2 \pi}{L} \, \left(\Delta_\pm-\frac{c}{24} \right)=\mp \frac{1}{ L} \intinf \!\! \frac{dx}{2 \pi i } \, e^{\pm x} 
\log \frac{1+e^{i \, Z_\pm(x+i \, 0)}}{1+e^{-i \, Z_\pm(x-i \, 0)}}.
\end{split}
\end{equation}

Standard UV analysis techniques \cite{Destri:1994bv,Destri:1997yz,Fioravanti:1996rz,Feverati:1998dt}, applied to the kink equations (\ref{kinksolm}) and (\ref{kinksolp}) together with the plateau solution (\ref{z0value}), yield the following expressions for the chiral energies:
\begin{equation} \label{EpmCFTcomputed}
\begin{split}
E_0^\pm(L)&=-\frac{\pi}{12 \, L} \, \left(1-6\, (1-\nu)\, \left(\frac{\al_z}{\pi}\right)^2 \right).
\end{split}
\end{equation}
In the complex Liouville CFT formulation, these chiral energies correspond to a state whose conformal dimensions are given by
\begin{equation} \label{DLCFT}
\begin{split}
\Delta_\pm \to &\Delta_{1\pm \kappa_z}, \qquad \text{with} \quad \kappa_z=\frac{\al_z}{\pi} \, \frac{1-\nu}{\nu},
\end{split}
\end{equation}
where $\Delta_{1\pm \kappa_z}$ is obtained from (\ref{Dalfa}) by setting $\al \to 1 \pm \kappa_z$.

The free parameter $\al_z$ can be used for two different purposes. In \cite{ujabb}, it was used to describe
different states of the complex Liouville theory. On the other hand, with special choices of $\al_z$
\cite{Fioravanti:1996rz,Feverati:1999sr}, it can be used to describe the minimal models.
In this paper, we use the twist parameter for the latter purpose.

As pointed out in \cite{Fioravanti:1996rz}, choosing $\al_z$ according to
\begin{equation}  \label{alz_choice}
\begin{split}
\al_z \to k \,\frac{\pi}{p}, \qquad \text{with} \quad k=1,2,...,p-1, 
%\in \mathbb{Z}\setminus \{0\},
\end{split}
\end{equation}
where $p$ is a positive integer, allows one to describe different vacuum states
of the minimal models ${\cal M}_{p,p+1}$ perturbed by the operator $\Phi_{1,3}$.

The choice (\ref{alz_choice}) for vacuum states is subject to the restriction
\[
-\frac{p+1}{2\,p}\,\pi < \al_z \leq \frac{p+1}{2\,p}\,\pi,
\]
which follows from the range of validity of the solution (\ref{z0value}) for the plateau equation.

In this paper, we use the twist parameter $\al_z$ to describe 
%precisely for this purpose. Namely, we consider
minimal models perturbed by the operator $\Phi_{1,3}$ and use the UV limit of finite-volume
expectation values of local operators to obtain three-point couplings of the corresponding
unperturbed minimal CFT with two coinciding operators.

More concretely, we work out in detail the case of the ${\cal M}_{5,6}$  CFT with
A-type modular invariant partition function, the tetracritical Ising CFT. 
In this case, the relevant twist parameter 
values{\footnote{The value $k=4$ is excluded, because in this case the plateau-value $z_0$ 
given by (\ref{z0value}) is not in the allowed range $|z_0|\leq \pi.$}} 
are
\begin{equation}\label{alfa_k}
\begin{split}
\al_k = k \,\frac{\pi}{5}, \qquad k=1,2,3.
\end{split}
\end{equation}

\section{Minimal models} \label{6}

In this section, we recall the main properties and results of Virasoro minimal models that are relevant for the purposes of the subsequent sections of the paper.

A Virasoro minimal model $\mathcal{M}_{p,p^{\prime}}$ is characterized by the central charge \cite{Belavin:1984vu}:
\begin{equation}
c_{\text{M}}=1-\frac{6(p-p^{\prime})^{2}}{pp^{\prime}}\label{cpp}%
\end{equation}
where $p$ and $p^{\prime}$ are two co-prime integers. The principal unitary series corresponds to $p^{\prime}=p+1$.
The central charge formula (\ref{cpp}) can be obtained from (\ref{centLiou}) by taking
\begin{equation}
\beta=\sqrt{p/p^{\prime}}\label{betapp} \qquad \text{or equivalently} \quad \nu=1-\frac{p}{p'}.%
\end{equation}
Throughout, we assume $p<p^{\prime}$, so that $\beta<1$. We focus on the unitary series, $p'=p+1$, for which $\nu=\tfrac{1}{p+1}$, as defined in (\ref{pnu}).

The primary operator content of a minimal model is given by the set of degenerate fields $\Phi_{m,n}$, where $(m,n)$ is a pair of integers. Their conformal dimensions are given by the Kac formula \cite{Kac}:
\begin{equation} 
\begin{split}\label{Dmn}%
\Delta_{m,n}=
\frac{\nu^2}{4 \, (1-\nu)} \left[ \left(\frac{m}{\nu}-n \frac{1-\nu}{\nu} \right)^2 -1 \right]
=\frac{\nu^2}{4 \, (1-\nu)}\alpha_{m,n}(\alpha_{m,n}-2), 
\qquad &1\leq m\leq p-1, \\
&1 \leq n \leq p'-1.
\end{split}
\end{equation}

In the last parameterization, in terms of $\alpha_{m,n}$, there are two equivalent choices related by the replacement
\begin{equation}
    \alpha_{m,n} \leftrightarrow 2-\alpha_{m,n}.
\end{equation}
For definiteness, in what follows we choose
\begin{equation} \label{amn}
    \alpha_{m,n}
    = \frac{1-\nu}{\nu}(n-1)-\frac{m-1}{\nu},
\end{equation}
where $\nu$ is given by (\ref{betapp}), as in all the preceding formulas.

The existence of a null vector at level $m n$ restricts the form of the operator product expansions of the degenerate fields $\Phi_{m,n}$ to a particularly simple form \cite{Belavin:1984vu}:
\begin{equation}  \label{minOPE}%
\Phi_{m_{1},n_{1}}\Phi_{m_{2},n_{2}}=\sum_{(m_{3},n_{3})}C_{(m_{1}%
,n_{1})(m_{2},n_{2})}^{(m_{3},n_{3})}\left[  \Phi_{m_{3},n_{3}}\right].
\end{equation}

The structure constants $C_{(m_{1},n_{1})(m_{2},n_{2})}^{(m_{3},n_{3})}$
depend, of course, on the normalization of the fields $\Phi_{m,n}$. In this
paper, we adopt the standard CFT normalization, in which the two-point functions are given by
\begin{equation}
\left\langle \Phi_{m,n}(z,\bar{z})\Phi_{m,n}(0)\right\rangle _{\text{CFT}}%
=\frac1{\left(  z\bar z\right)  ^{2\Delta_{m,n}}}\label{CFTmn}.%
\end{equation}
With this normalization, the structure constants coincide with the three-point
couplings (\ref{cftexpL}):
\begin{equation}  \label{CFT3point}
C_{(m_{1},n_{1})(m_{2},n_{2})}^{(m_{3},n_{3})}=C_{(m_{1},n_{1})(m_{2}%
,n_{2})(m_{3},n_{3})}.
\end{equation}

In this paper, we consider minimal models with an $A$-type modular invariant partition function. In this case, all fields in the Kac table enter the theory with equal left- and right-moving conformal weights. The structure constants are further restricted by the fusion rules, which also follow from the vanishing of the null vectors. The well-known fusion rules for minimal models with an $A$-type modular invariant partition function determine which of the OPE coefficients in (\ref{minOPE}) may be non-zero:
\begin{equation} \label{fusionrulemin}
\begin{split}
&C_{(m_{1},n_{1})(m_{2},n_{2})}^{(m_{3},n_{3})} \neq 0, \qquad \text{if: } \quad \\
& m_3 =|m_1-m_2|+1,|m_1-m_2|+3,\dots, \text{min}(m_1+m_2-1,2 \, p-m_1-m_2-1), \\ 
& n_3 =|n_1-n_2|+1,|n_1-n_2|+3,\dots, \text{min}(n_1+n_2-1,2 \, p'-n_1-n_2-1). 
\end{split}
\end{equation}
The structure constants $C_{(m_{1},n_{1})(m_{2},n_{2})}^{(m_{3},n_{3})}$ have
been computed explicitly as products of gamma functions by Dotsenko
and Fateev \cite{DF}.

In a genuine minimal model $\mathcal{M}_{p,p^{\prime}}$, there is a finite
set of primary fields $\Phi_{m,n}$ with $1\leq m\leq p-1$ and $1\leq
n\leq p^{\prime}-1$ that forms a closed operator product algebra. In these models, the
fields $\Phi_{m,n}$ and $\Phi_{p-m,p^{\prime}-n}$ are identified, so that the theory contains 
a total number of $(p-1)(p^{\prime}-1)/2$ independent
primary fields \cite{Belavin:1984vu}. The possible values of the conformal weights are given by the Kac table (\ref{Dmn}).

We note that the particularly simple form of the fusion rules in (\ref{fusionrulemin}) makes use of the full index range
$1\leq m\leq p-1$ and $1\leq n\leq p^{\prime}-1$
of the Kac table of the minimal models. Nevertheless, as mentioned above, only $(p-1)(p^{\prime}-1)/2$ primary fields are independent, with the remaining fields identified under the reflection
$\Phi_{m,n}\sim\Phi_{p-m,p^{\prime}-n}$.
Thus, if one restricts the fields to a chosen set of $(p-1)(p^{\prime}-1)/2$ independent entries of the Kac table\footnote{The choice of representatives is arbitrary.}, any field appearing on the right-hand side of a fusion rule that lies outside this chosen set should be replaced by its reflected representative,
$(m,n)\leftrightarrow(p-m,p^{\prime}-n)$,
so that the fusion rules are expressed entirely in terms of the selected fields.

The non-zero three-point couplings of minimal models can be obtained from the corresponding 
three-point structure constants of complex Liouville CFT \cite{Zamolodchikov:2005fy}. 
In particular, for triples of primary fields satisfying the minimal-model fusion rules,  
the structure constants are obtained by evaluating the complex Liouville 
structure constants at the minimal-model values of the $\al$-parameters specified in (\ref{amn}).

%The non-zero three-point couplings of minimal models can be obtained from those of 
%Liouville conformal field theory by performing an appropriate analytic
%continuation in the parameters of the model \cite{Zamolodchikov:2005fy}.
%In this framework, the structure constants of minimal models coincide with those of
%a complex Liouville CFT when the $\al$-parameters of the operators are set to
%their minimal-model values (\ref{amn}).

Consider the three-point function of canonically normalized operators in the complex Liouville CFT:
\begin{equation} \label{3ptCM}
\begin{split}
\langle \tilde{\phi}_{\al_1}(z_1,\bar{z}_1) \tilde{\phi}_{\al_2}(z_2,\bar{z}_2) 
\tilde{\phi}_{\al_3}(z_3,\bar{z}_3) \rangle&=
\frac{C_M(\al_1,\al_2,\al_3)}{(z_{12} \bar{z}_{12})^{\Delta_{12,3}} \,    
(z_{23} \bar{z}_{23})^{\Delta_{23,1}} \,(z_{31} \bar{z}_{31})^{\Delta_{31,2}}
}, \\
\qquad \text{with} \qquad z_{ij}=z_i-z_j, \qquad \text{and} \qquad \Delta_{ij,k}&={\Delta_i+\Delta_j-\Delta_k}. 
\end{split}
\end{equation}

The symmetric function $C_M(\alpha_1,\alpha_2,\alpha_3)$ denotes the three-point
couplings of the complex Liouville CFT in the canonical normalization.
The conformal bootstrap yields the following result \cite{Zamolodchikov:2005fy}
for the ratio of these three-point couplings, which is the primary quantity of
interest in this paper:
\begin{equation} \label{CMalfa}
\begin{split}
&\frac{C_M(\al+2\frac{1-\nu}{\nu},\al',\al')}{C_M(\al,\al',\al')}={\cal N}_M(\al)\,
\frac{\gamma(1+\tfrac{\nu\, \al}{2}-\nu  \al')\, \gamma(1-2\nu+\tfrac{\nu\, \al}{2}+\nu \al')}
{\gamma(\nu-\tfrac{\nu\, \al}{2})^2}, \\
%&{\cal N}_M(\al)=\frac{(\nu \al+1-2 \nu)(\nu \al+2-3 \nu)}{\gamma(\nu \al+2-2\nu)} \, 
%\frac{1}{\sqrt{\gamma(\nu \al+1-\nu) \, \gamma(\nu \al+3-3 \nu)}},
&{\cal N}_M(\al)=-\sqrt{\frac{(\nu \al+1-2 \nu)^2\, (\nu \al+2-3 \nu)^2}{\gamma^2(\nu \al+2-2\nu) \,
 \gamma(\nu \al+1-\nu) \, \gamma(\nu \al+3-3 \nu)}},
\end{split}
\end{equation}
where ${\cal N}_M(\al)$ ensures the canonical normalization of the operators.
Here we have specialized to the case in which the second and third operators in
the three-point coupling are identical, $\al_2=\al_3=\al'$, as this is the case
relevant for the expectation values computed within the integrable framework of
section \ref{3}.
For the minimal-model values of $\al$ given by (\ref{amn}), we have

\begin{equation} \label{aminmn}
\begin{split}
\al_{m,n}+2\frac{1-\nu}{\nu}=\al_{m,n+2}, \qquad 1\leq m \leq p-1, \quad 1\leq n \leq p'-3.
\end{split}
\end{equation}
Thus, from (\ref{CMalfa}), the following ratio of three-point couplings can be obtained
in the ${\cal M}_{p,p+1}$ minimal models:
%%%
\begin{equation} \label{CMalfamin}
\begin{aligned}
& \frac{C^{(m,n+2)}_{(m',n'),(m',n')}}{C^{(m,n)}_{(m',n'),(m',n')}}=
\frac{C_M(\al_{m,n+2},\al_{m',n'},\al_{m',n'})}
     {C_M(\al_{m,n},\al_{m',n'},\al_{m',n'})},
\qquad
\begin{aligned}
1 &\leq m,m' \leq p-1,\\[-1mm]
1 & \leq n' \leq p'-1, \qquad 1  \leq n \leq p'-3,
\end{aligned}
\\[2mm]
& \frac{C_M(\al_{m,n+2},\al_{m',n'},\al_{m',n'})}
     {C_M(\al_{m,n},\al_{m',n'},\al_{m',n'})}
=\!{\cal N}_M(\al_{m,n})
\frac{\gamma(1\!+\!\tfrac{\nu \al_{m,n}}{2}\!-\!\nu \al_{m',n'})
      \gamma(1\!-\!2\nu\!+\!\tfrac{\nu \al_{m,n}}{2}\!+\!\nu \al_{m',n'})}
     {\gamma(\nu\!-\!\tfrac{\nu \al_{m,n}}{2})^2},
\\
%& {\cal N}_M(\al_{m,n})
%=\frac{(\nu \al_{m,n}+1-2 \nu)(\nu \al_{m,n}+2-3 \nu)}
%       {\gamma(\nu \al_{m,n}+2-2\nu)}
%\,\frac{1}
%{\sqrt{\gamma(\nu \al_{m,n}+1-\nu)\,
%        \gamma(\nu \al_{m,n}+3-3 \nu)}}.
& {\cal N}_M(\al_{m,n})
=-\sqrt{\frac{(\nu \al_{m,n}+1-2 \nu)^2 \, (\nu \al_{m,n}+2-3 \nu)^2 }
       {\gamma^2(\nu \al_{m,n}+2-2\nu) \, \gamma(\nu \al_{m,n}+1-\nu)\,
        \gamma(\nu \al_{m,n}+3-3 \nu)}}.
\end{aligned}
\end{equation}
provided that the three-point coupling in the denominator of the ratio is non-zero.  
The integrable formulation of such three-point couplings in Virasoro minimal models is 
the primary focus of this paper. These ratios arise as UV limits of finite-volume expectation values,
${\langle \Phi_{\al_{m,n}+2\frac{1-\nu}{\nu}} \rangle}/{\langle \Phi_{\al_{m,n}} \rangle}$,
which, as summarized in Sections \ref{3} and \ref{4}, can be computed using integrability 
and the fermionic basis of the sine-Gordon model. To demonstrate how the integrable formulation 
works, we elaborate on the ${\cal M}_{5,6}$ CFT case in detail in the remainder of the paper.

\section{Specialization: the ${\cal M}_{5,6}$ tetracritical Ising  CFT} \label{7}

We now specialize the results of the previous sections to the ${\cal M}_{5,6}$ minimal CFT.  
It is well known that this Virasoro minimal model admits two modular-invariant
partition functions, corresponding to the $A$- and $D$-type modular invariants.
The $D$-type modular invariant describes the three-state Potts model. 
In this paper, however, we consider the theory with the $A$-type modular-invariant
partition function, commonly referred to as the tetracritical Ising  CFT, 
and provide an integrable formulation for this case. 
The Kac table containing the conformal dimensions of the Virasoro primary fields is
given by: 
\begin{equation} \label{KacM56}
\begin{pmatrix}
0 & \tfrac{1}{8} & \tfrac{2}{3} & \tfrac{13}{8}  & 3 \\
\tfrac{2}{5} & \tfrac{1}{40} & \tfrac{1}{15} & \tfrac{21}{40} & \tfrac{7}{5} \\
\tfrac{7}{5} & \tfrac{21}{40} & \tfrac{1}{15} & \tfrac{1}{40} & \tfrac{2}{5} \\ 
3 & \tfrac{13}{8} & \tfrac{2}{3} & \tfrac{1}{8} & 0 
 \end{pmatrix}
\end{equation}
Using the field identification $\Phi_{m,n} \sim \Phi_{5-m,6-n},$ the independent fields of the
theory can be represented by the first two rows of the Kac table. In the $A$-type invariant
case, all primary fields have equal left- and right-moving conformal dimensions. Thus, the
indices labeling the Kac table can also be used to label the operators of the modular-invariant
theory.

For convenience, we introduce the following notation for these fields:
\begin{equation} \label{fieldsM56}
\begin{pmatrix}
0 & \tfrac{1}{8} & \tfrac{2}{3} & \tfrac{13}{8}  & 3 \\
\tfrac{2}{5} & \tfrac{1}{40} & \tfrac{1}{15} & \tfrac{21}{40} & \tfrac{7}{5} 
 \end{pmatrix} \rightarrow 
\begin{pmatrix}
\bf{1} & X & Y & Z  & U \\
E & M & S & N & P 
\end{pmatrix}=
\begin{pmatrix}
\tilde{\Phi}_0 & \tilde{\Phi}_5 & \tilde{\Phi}_{10} & \tilde{\Phi}_{15}  & \tilde{\Phi}_{20} \\
\tilde{\Phi}_{-6} & \tilde{\Phi}_{-1} & \tilde{\Phi}_4 & \tilde{\Phi}_{9} & \tilde{\Phi}_{14}
\end{pmatrix}, 
\end{equation}
where the operators corresponding to the first two rows of the Kac table (\ref{KacM56})
are displayed in three different notations. The first matrix lists the conformal dimensions
of the primary fields. The second introduces, for convenience, a capital-letter notation
for the fields with the corresponding left- and right-moving conformal dimensions, while
the third gives the corresponding primary fields in the complex Liouville theory notation
(\ref{primLiou}). All fields in (\ref{fieldsM56}) are taken to be in the canonical
normalization (\ref{Cannorm}).

The UV limit of the formulas (\ref{primVEV}) allows us to compute OPE coefficients
involving two coinciding operators \cite{enjhep,ujabb}. Therefore, the fusion rules
(\ref{fusionrulemin}) for products of coinciding operators are of particular relevance
to us. In the lettered notation, these fusion rules take the form
\begin{equation} \label{letterfusion}
\begin{split}
\bf{1} \cdot \bf{1} &\sim \bf{1}, \\ 
X \cdot X &\sim {\bf{1}}+Y, \\
Y \cdot Y &\sim {\bf{1}}+Y+U, \\
Z \cdot Z &\sim {\bf{1}}+Y, \\
U \cdot U &\sim {\bf{1}}, \\
E \cdot E &\sim {\bf{1}}+P, \\
M \cdot M &\sim {\bf{1}}+Y+S+P, \\
S \cdot S &\sim {\bf{1}}+Y+U+E+S+P, \\
N \cdot N &\sim {\bf{1}}+Y+S+P, \\
P \cdot P &\sim {\bf{1}}+P. \\ 
\end{split}
\end{equation}
In this model, the elementary shift in the $\al$-parameter appearing in the expectation-value
formulas (\ref{primVEV}) is $2\tfrac{1-\nu}{\nu}=2p=10,$ since $p=5$ for 
the ${\cal M}_{5,6}$ model. In terms of the
Kac-table indexing used in (\ref{fieldsM56}), this shift corresponds to moving
two positions along a row. Consequently, ratios of expectation values of fields
that are second-nearest neighbours within a row of the Kac table can be computed
within the formalism of Section \ref{3}, provided that the corresponding ratio is
finite and well defined in the minimal CFT.{\footnote{In particular, the ratio
must not be of the $0/0$ type, as such expressions are ill-defined in the minimal
CFT, even though the corresponding limit in the complex Liouville CFT may yield a finite result.  
}}

As follows from (\ref{cftexpL}), the UV limit of a finite-volume expectation value gives access
to the corresponding OPE coefficient or three-point coupling{\footnote{In the canonical, or standard, CFT normalization used in this paper, the OPE coefficients are identical to three-point couplings. Thus, throughout the following, we use these terms interchangeably.}}:
$$ \langle A|B|A \rangle=\langle B \rangle_A \to C_{AA}^B=C_{BAA},$$
for arbitrary primaries $A$ and $B$ of the theory. Focusing on the fusion rules
(\ref{letterfusion}) and on the set of operators whose expectation values can be computed
within the integrable framework of Section \ref{3}, we find that, in principle, the following
expectation values and ratios can be computed:
\begin{equation} \label{fullexpvalset}
\begin{split}
\langle Y \rangle_A \quad &: \quad A \in \{X,Y,Z,M,S,N \}, \\
\langle U \rangle_A \quad &: \quad A \in \{Y,S\}, \\
\frac{\langle E \rangle_A}{\langle S \rangle_A } \quad &: \quad A \in \{ S \}, \\
\frac{\langle P \rangle_A}{\langle S \rangle_A} \quad &: \quad A \in \{M,S,N \}.
\end{split}
\end{equation}

In this paper, for simplicity, we restrict our attention to the cases in which the operator $A$ appearing on both sides of the matrix element can be described by a twisted ground-state NLIE. Following from (\ref{alfa_k}), 
in the ${\cal M}_{5,6}$ CFT, three states satisfying this criterion can be identified, corresponding to the following three values of the twist parameter $\al_z$ in (\ref{DDV}):
\begin{itemize}
\item $\al_z=\frac{\pi}{5} \rightarrow \Delta_\pm=0,$ corresponding to the identity operator: ${\bf 1}=\tilde{\Phi}_{0},$ 
\item $\al_z=\frac{2 \, \pi}{5} \rightarrow \Delta_\pm=\frac{1}{40},$ corresponding to the operator 
${M}=\tilde{\Phi}_{-1},$ 
\item $\al_z=\frac{3 \pi}{5} \rightarrow \Delta_\pm=\frac{1}{15},$ corresponding to the operator ${S}=\tilde{\Phi}_{4}.$ 
\end{itemize}
One might expect the value $\al_z=\frac{4\pi}{5}$ to complete this sequence. However, the plateau equations (\ref{plateq}) do not admit a ground-state-like solution of the form (\ref{z0value}) for this value of $\al_z$.

The case $\al_z=\frac{\pi}{5}$ corresponds to the identity operator and is therefore trivial.  
In contrast, the cases $\al_z=\frac{2 \pi}{5}$ and $\al_z=\frac{3 \pi}{5}$ lead to non-trivial results. They correspond to the sandwiching operators
$A=M=\tilde{\Phi}_{-1}$ and $A=S=\tilde{\Phi}_{4}$, respectively.

Thus, the expectation values that can be computed using twisted ground-state
NLIEs{\footnote{The omitted states correspond to excited states in the NLIE description, which in principle can
also be treated \cite{Hegedus:2019rju} within the integrable formalism of section \ref{3},
but this is beyond the scope of the present paper.}}
and are relevant for the purposes of this paper are the following:
\begin{equation} \label{expvalset}
\begin{split}
\langle Y \rangle_A \quad &: \quad A \in \{M,S \}, \\
\langle U \rangle_A \quad &: \quad A \in \{S\}, \\
\frac{\langle E \rangle_A}{\langle S \rangle_A} \quad &: \quad A \in \{ S \}, \\
\frac{\langle P \rangle_A}{\langle S \rangle_A} \quad &: \quad A \in \{M,S \}.
\end{split}
\end{equation}
In the sequel, we provide their integrable description. Through the UV relation between finite-volume expectation values and OPE coefficients, this gives access to the following OPE coefficients and ratios:
\begin{equation} \label{OPEset}
\begin{split}
C_{SS}^Y, &\quad C_{SS}^U \quad C_{MM}^Y, \\
\frac{C_{SS}^E}{C_{SS}^S}, &\quad \frac{C_{SS}^P}{C_{SS}^S}, \quad \frac{C_{MM}^P}{C_{MM}^S}. 
\end{split}
\end{equation}
Their explicit values can either be computed directly from null-vector %decoupling 
conditions in the Virasoro algebra 
or obtained from the existing literature \cite{Petkova:1994zs,Runkel:1998he,Zamolodchikov:2005fy}:
\begin{equation} \label{OPEsetvalues}
\begin{split}
C_{SS}^Y=\frac{\sqrt{2}}{6}, &\qquad \qquad C_{SS}^U=\frac{1}{2106} 
\qquad \qquad C_{MM}^Y=\frac{1}{12 \cdot 2^{1/6}}, \\
\frac{C_{SS}^E}{C_{SS}^S}=\frac{1}{\sqrt{2}}, &\qquad \qquad
\frac{C_{SS}^P}{C_{SS}^S}=\frac{1}{21 \, \sqrt{2} }, \qquad \quad
\frac{C_{MM}^P}{C_{MM}^S}=\frac{3 \cdot 2^{1/6}}{224}. 
\end{split}
\end{equation}
In the sequel, we provide the integrable description of these three OPE coefficients and three OPE coefficient ratios within the integrability-based formalism described in sections \ref{3} and \ref{4}.

\section{Integrable formulation for the ${\cal M}_{5,6}$  CFT} \label{8}

In this section, we apply the results summarized in section \ref{4} to describe specific ratios
of three-point couplings in the ${\cal M}_{5,6}$ CFT with A-type modular invariant partition function in terms of
the building blocks of the integrable formulation of the finite-volume spectrum of the theory.

In the previous section, we identified the set of three-point couplings (\ref{OPEset}) that can be
accessed within the integrable framework considered here. To formulate the corresponding
integrable expressions, we first rewrite the three-point function formula (\ref{calC3res}) for
complex Liouville theory, discussed in Section~\ref{4}, in terms of canonically normalized fields.

Analogously to (\ref{3ptL}), we denote by
$\tilde{C}_L(\alpha,m|1-\kappa,1+\kappa)$  the ratio of three-point functions on the cylinder
for canonically normalized fields in complex Liouville CFT:
\begin{equation} \label{3ptLcan}
\begin{split}
\tilde{C}_L(\alpha,m|1-\kappa,1+\kappa) = \, 
\frac{\langle \tilde{\Phi}_{1-\kappa}(-\infty) \tilde{\Phi}_{\alpha+2 \,m\, \tfrac{1-\nu}{\nu}}(0) \tilde{\Phi}_{1+\kappa}(\infty)\rangle_{CFT}}{\langle \tilde{\Phi}_{1-\kappa}(-\infty) \tilde{\Phi}_{\alpha}(0) \tilde{\Phi}_{1+\kappa}(\infty) \rangle_{CFT}}.
\end{split}
\end{equation}
Taking into account the modified normalization of the fields, the corresponding expression
can be obtained from (\ref{calC3res}) as
\begin{equation} \label{calC3rescan}
\begin{split}
\tilde{C}_L(\alpha,m|1-\kappa,1+\kappa)&=  \tilde{V}_m(\al|\nu) \,\, {\cal D}_{c|-}^{(m)}(\al,\al_z(\kappa)|\nu) \, \,
{\cal D}_{I|+}^{(m)}(\al,\al_z(\kappa)|\nu), 
\end{split}
\end{equation}
with
\begin{equation} \label{calC3resauxcan}
\begin{split}
\tilde{V}_m(\al|\nu)&=  \left(\tfrac{i }{\pi \,\nu } \right)^m 
\left(\frac{\Pi(\nu)}{\pi} \right)^{2 \, m \, \nu \, (\alpha-1)-2 \, m^2\,(\nu-1)} 
 \tilde{C}_m(\alpha),
\end{split}
\end{equation}
where $\tilde{C}_m(\alpha)$ is given by (\ref{Cm}). The only modification with respect to
(\ref{calC3res}) is the replacement
${V}_m(\al|\mu,\nu) \to \tilde{V}_m(\al|\nu)$.
This factor is independent of $\kappa$ and therefore does not depend on the operators
$\Phi_{1-\kappa}$ and $\Phi_{1+\kappa}$. It is thus associated solely with the normalization
of the fields and does not affect the nontrivial $\kappa$-dependent part of the three-point function.

We are now in a position to give the integrable formulation of the set of OPE coefficients in (\ref{OPEset}). The corresponding expressions are as follows: %%%%%%%%%
\begin{equation} \label{CYMM}
\begin{split}
\langle Y \rangle_M=\langle \tilde{\Phi}_{10} \rangle_{\Delta_{-1}} \to C^Y_{MM}=\tilde{C}_L(0,1|\!\!-\!\!1,3)=
\tilde{V}_1(0|\tfrac{1}{6}) \,\, {\cal D}_{c|-}^{(1)}(0,\tfrac{2 \, \pi}{5}|\tfrac{1}{6}) \, \,
{\cal D}_{I|+}^{(1)}(0,\tfrac{2 \, \pi}{5}|\tfrac{1}{6}), \\
\end{split}
\end{equation}
%\tilde{V}_m(\al|\nu) \,\, {\cal D}_{c|-}^{(m)}(\al,\al_z(\kappa)|\nu) \, \,{\cal D}_{I|+}^{(m)}(\al,\al_z(\kappa)|\nu)
\begin{equation} \label{CYSS}
\begin{split}
\langle Y \rangle_S=\langle \tilde{\Phi}_{10} \rangle_{\Delta_4} \to C^Y_{SS}=\tilde{C}_L(0,1|\!\!-\!\!2,4)=
\tilde{V}_1(0|\tfrac{1}{6}) \,\, {\cal D}_{c|-}^{(1)}(0,\tfrac{3 \, \pi}{5}|\tfrac{1}{6}) \, \,
{\cal D}_{I|+}^{(1)}(0,\tfrac{3 \, \pi}{5}|\tfrac{1}{6}), \\
\end{split}
\end{equation}
\begin{equation} \label{CUSS}
\begin{split}
\langle U \rangle_S=\langle \tilde{\Phi}_{20} \rangle_{\Delta_4} \to C^U_{SS}=\tilde{C}_L(0,2|\!\!-\!\!2,4)=
\tilde{V}_2(0|\tfrac{1}{6}) \,\, {\cal D}_{c|-}^{(2)}(0,\tfrac{3 \, \pi}{5}|\tfrac{1}{6}) \, \,
{\cal D}_{I|+}^{(2)}(0,\tfrac{3 \, \pi}{5}|\tfrac{1}{6}), \\
\end{split}
\end{equation}
\begin{equation} \label{CPSMM}
\begin{split}
\frac{\langle P \rangle_M}{\langle S \rangle_M}\! =\!  \frac{\langle \tilde{\Phi}_{14} \rangle_{\Delta_{-1}}}{\langle \tilde{\Phi}_{4} \rangle_{\Delta_{-1}}}
\to \frac{C^P_{MM}}{C^S_{MM}}=\tilde{C}_L(4,1|\!\!-\!\!1,3)=
\tilde{V}_1(4|\tfrac{1}{6}) \,\, {\cal D}_{c|-}^{(1)}(4,\tfrac{2 \, \pi}{5}|\tfrac{1}{6}) \, \,
{\cal D}_{I|+}^{(1)}(4,\tfrac{2 \, \pi}{5}|\tfrac{1}{6}), \\
\end{split}
\end{equation}
\begin{equation} \label{CPSSS}
\begin{split}
\frac{\langle P \rangle_S}{\langle S \rangle_S}\! =\!  \frac{\langle \tilde{\Phi}_{14} \rangle_{\Delta_4}}{\langle \tilde{\Phi}_{4} \rangle_{\Delta_4}}
\to \frac{C^P_{SS}}{C^S_{SS}}=\tilde{C}_L(4,1|\!\!-\!\!2,4)=
\tilde{V}_1(4|\tfrac{1}{6}) \,\, {\cal D}_{c|-}^{(1)}(4,\tfrac{3 \, \pi}{5}|\tfrac{1}{6}) \, \,
{\cal D}_{I|+}^{(1)}(4,\tfrac{3 \, \pi}{5}|\tfrac{1}{6}), \\
\end{split}
\end{equation}
\begin{equation} \label{CESSS}
\begin{split}
\frac{\langle E \rangle_S}{\langle S \rangle_S}\! =\!  \frac{\langle \tilde{\Phi}_{-6} \rangle_{\Delta_4}}{\langle \tilde{\Phi}_{4} \rangle_{\Delta_4}}
\to \frac{C^E_{SS}}{C^S_{SS}}=\tilde{C}_L(4,\!-1\!|\!\!-\!\!2,4)=
\tilde{V}_{-1}(4|\tfrac{1}{6}) \,\, {\cal D}_{c|+}^{(-1)}(4,\tfrac{3 \, \pi}{5}|\tfrac{1}{6}) \, \,
{\cal D}_{I|-}^{(-1)}(4,\tfrac{3 \, \pi}{5}|\tfrac{1}{6}). \\
\end{split}
\end{equation}

In the last formula, the result (\ref{calC3rescan}) is evaluated at the negative value $m=-1$. The definitions given in section \ref{4} for the quantities entering (\ref{calC3rescan}) are valid only for non-negative integer values of $m$. 
%The corresponding modifications required for negative values of $m$ can be found in \cite{Jimbo:2010jv} and 
%are given in appendix \ref{appB}.
The extension of these definitions to negative integer values of $m$ is discussed in \cite{Jimbo:2010jv} and presented in Appendix \ref{appB}.

Formulas (\ref{CYMM})-(\ref{CESSS}) %constitute the main result of the paper. They 
provide the integrable formulation of the three-point couplings and three-point coupling ratios in (\ref{OPEset}) for the ${\cal M}_{5,6}$ minimal CFT with A-type modular invariant partition function. This selected set of OPE coefficients and ratios is the maximal set accessible within the present framework under the following conditions:
\begin{itemize}
\item The fields are canonically normalized as in (\ref{Cannorm}).
\item At least two of the fields entering the OPE coefficient are identical.
\item The conformal dimension of the coinciding fields can be described by twisted ground-state kink 
NLIEs of the form (\ref{kinksolm}) and (\ref{kinksolp}). 
%\item They can be computed as UV limits of ratios of finite volume expectation values of vertex operators in the sine-Gordon model available
%within the method based on the fermionic basis worked out in \cite{JImbo:2010jv}.
\item They can be obtained as UV limits of specific ratios of finite-volume expectation values of vertex operators in the sine-Gordon model, which can be 
computed within the fermionic basis approach developed in \cite{Jimbo:2010jv}.
\end{itemize}

As it was mentioned at the end of section \ref{6}, 
in minimal models the fermionic basis approach \cite{Jimbo:2010jv} allows one to calculate all three-point coupling ratios of the form 
$$  \frac{C^{(n,m+2)}_{(n_1,m_1),(n_1,m_1)}}{C^{(n,m)}_{(n_1,m_1),(n_1,m_1)}}, \qquad 
1\leq n\leq  p-1, \quad 1 \leq m \leq p'-3, $$
where we use the Kac-table index notation for the three-point couplings. However, computing the full set of these ratios requires more than the twisted ground-state NLIEs considered in this paper; a generalization to excited-state NLIEs is also necessary. In view of the results of \cite{Hegedus:2019rju}, such a generalization appears to be feasible, but it is out of the scope of this paper.

\section{Summary and discussion } \label{9}

In this paper, we investigated the computation of three-point couplings using integrability in unitary Virasoro minimal CFT models ${\cal M}_{p,p+1}$, with $p \in \mathbb{N}$, 
whose partition functions have an $A$-type modular invariant.

We have shown that, using the Kac-table indexing of fields, ratios of three-point couplings, or equivalently of OPE coefficients, of the form
\begin{equation} \label{CCs}
\begin{split}
\frac{C^{(m,n+2)}_{(m_1,n_1),(m_1,n_1)}}{C^{(m,n)}_{(m_1,n_1),(m_1,n_1)}}, \qquad
1 \leq m,m_1 \leq p-1, \quad 1 \leq n \leq p-2, \quad n_1 \leq p,
\end{split}
\end{equation}
can be computed using available integrability techniques, to the best of our knowledge.

As a demonstration of this statement, we presented detailed formulas (\ref{CYMM})--(\ref{CESSS}) for the ${\cal M}_{5,6}$ tetracritical Ising CFT, where we obtained all non-trivial three-point coupling ratios of the form (\ref{CCs}) for which the conformal dimension, or equivalently the finite-volume energy, of the state $(m_1,n_1)$ in (\ref{CCs}) can be described by twisted ground-state kink NLIEs.

In deriving these explicit formulas, we relied on the method proposed in \cite{Bajnok:2022ucr} for obtaining three-point couplings in two-dimensional CFTs from integrability. Namely, we computed the UV limit of finite-volume expectation-value ratios of fields in massive integrable perturbations of unitary minimal CFTs by the relevant operator $\Phi_{13}$. The method for computing the corresponding finite-volume expectation-value ratios using integrability was developed in \cite{Jimbo:2010jv}, based on the fermionic basis discovered in the XXZ model \cite{Boos:2006mq} and in the sine-Gordon model \cite{Jimbo:2010jv}. 
We also made use of the results of \cite{ujabb}, which provide the leading UV behaviour of the finite-volume expectation-value ratios given in (\ref{one}) in the sine-Gordon model, and based on these the corresponding ratios of three-point couplings in complex Liouville CFT obtained using integrability.

Applying this framework to Virasoro minimal models required several additional steps beyond the results of \cite{ujabb}. In particular, we identified the relevant minimal-model fields and rewrote the corresponding formulas of \cite{ujabb} in the standard CFT normalization. We also addressed the singular behaviour arising from the special plateau values appearing in the kink NLIE description. Furthermore, we extended the results of \cite{ujabb} to negative values of the parameter $m$ appearing in (\ref{one}), as discussed in Appendix \ref{appD}. These developments were essential for obtaining the explicit three-point coupling ratios presented in this paper and constitute an extension of the integrability-based framework to Virasoro minimal models.

In this paper, for simplicity, we restricted ourselves to the cases in which the conformal dimensions of the operators $\Phi_{m_1,n_1}$ in (\ref{CCs}) are described by ground-state kink NLIEs. However, an extension to excited-state NLIEs is also possible \cite{Hegedus:2019rju}. This implies that, in principle, all non-trivial\footnote{Here, the word non-trivial means that the ratio is neither divergent nor ill-defined as a $0/0$ expression.} three-point coupling ratios of the type (\ref{CCs}) can be computed from integrability in the tetracritical Ising CFT and in any other unitary minimal CFT with an $A$-type modular invariant partition function.

Thus, our results demonstrate that the integrability-based framework can be extended beyond complex Liouville CFT to Virasoro minimal models, providing access to non-trivial three-point coupling data using currently available integrability techniques.

%We hope that our work represents an important step on the long road towards the ambitious goal of computing three-point couplings in CFTs from the underlying structures of integrability, and that a better understanding of such a relatively simple two-dimensional setting may lead to interesting formulas even in more complicated CFTs originating from planar supersymmetric gauge theories.

We hope that our work represents a step towards the ambitious goal of deriving three-point couplings in CFTs from the underlying structures of integrability. A deeper understanding of this relatively simple two-dimensional setting may eventually provide useful insights into more complicated CFTs, including those arising from planar supersymmetric gauge theories.

%%%%%%%%%%%%%%

\vspace{1cm}
{\tt Acknowledgments}

\noindent 
The authors would like to thank Zoltan Bajnok and Romuald Janik for useful discussions. 
The research reported in this paper was supported  by the National Research, Development and Innovation 
Office (NKFIH), Hungary, under the OTKA Grant NKKP-152467.

\appendix

%%%%%%%%%%%%%%%%%%%%%%%%%%%%%%%%%%%%%%%%%%%%%%%%%%%%%%%%%%%%%%%%%%%%%
\section{The large argument expansion of the kernel $G_\al(x)$} \label{appA}

The large-argument series expansion of the kernel $G_\al(x)$ (\ref{Galpha}) is useful for two reasons.
First, it provides an alternative series representation of the kernel that is useful for numerical
computations in regimes where the accurate numerical evaluation of the original Fourier representation
(\ref{Galpha}) becomes challenging due to the highly oscillatory nature of the integrand.

Second, such a series representation of $G_\al(x)$ allows us to determine the qualitative large-argument
behavior of the kink functions ${\cal G}_{\pm(2j-1)}^{(\pm \al)(\pm)}(x)$ from the linear equations
(\ref{kinkmalpha}) and (\ref{kinkpalpha}) that they satisfy.

The large-argument asymptotic expansion of $G_\al(x)$ can be derived from its Fourier-integral
representation (\ref{Galpha}) by means of the residue theorem. We present the corresponding series
expansions at $\pm\infty$, which take the form
\begin{equation} \label{Gsoral}
\begin{split}
G_\al(x)&\stackrel{x\to +\infty}{=}\sum\limits_{k=0}^\infty \hat{C}_k^{(\al)} \, e^{-(1+2k) x} +
\sum\limits_{k=1}^\infty \tilde{C}_k^{(\al)} \, e^{-\tfrac{2k-\al}{p} x},  
\qquad 0\leq \al <2, \\ 
G_\al(x)&\stackrel{x\to -\infty}{=}-\sum\limits_{k=0}^\infty \hat{C}_{-1-k}^{(\al)} \, e^{(1+2k) x} -
\sum\limits_{k=0}^\infty \tilde{C}_{-k}^{(\al)} \, e^{\tfrac{2k+\al}{p} x},  
\qquad 0\leq \al <2, \\
\mbox{with} \qquad
\hat{C}_k^{(\al)}&=-\frac{1}{\pi} \cot\left[ (1+2 k) \tfrac{\pi \, p}{2}+\frac{\pi \, \al}{2} \right],  \qquad
\tilde{C}_k^{(\al)}=\frac{1}{p \, \pi} \tan\left[ \tfrac{\pi}{2 \, p} (2k-\al) \right].
\end{split}
\end{equation}
These series representations imply, through (\ref{kinkmalpha}) and (\ref{kinkpalpha}), the following
series representations for the functions ${\cal G}_{1-2j}^{( \al)(-)}(x)$ and
${\cal G}_{2k-1}^{(- \al)(+)}(x)$:
\begin{equation} \label{scGpmasy}
\begin{split}
{\cal G}_{-(2j-1)}^{(\alpha)(-)}(x)-e^{-(2j-1)\, x} \,\, &\stackrel{x \to -\infty}{=} \sum\limits_{n=1-\Theta(\alpha)}^\infty a_n^{(-(2j-1),\alpha)} \, e^{\tfrac{\alpha+2 n}{p} x}+
 \sum\limits_{n=0}^\infty b_n^{(-(2j-1),\alpha)} \, e^{(1+2 n)\,x}, \\
{\cal G}_{+(2j-1)}^{(-\alpha)(+)}(x)-e^{(2j-1)\, x} \,\, &\stackrel{x \to \infty}{=} \! \! \! \! \! \sum\limits_{n=1-\Theta(\alpha)}^\infty \!\!\!\! a_n^{(+(2j-1),-\alpha)} \, e^{-\tfrac{\alpha+2 n}{p} x}+
 \sum\limits_{n=0}^\infty b_n^{(+(2j-1),-\alpha)} \, e^{-(1+2 n)\,x},
\end{split}
\end{equation}
where $\Theta(\al)$ denotes the unitstep function with $\Theta(0)=0$ value at the origin. 
The structure of these series ensures the convergence of the integrals 
%$I_{n,0}^{(k)}$ (\ref{In1k}) and 
$I_{n,1}^{(k)}$ (\ref{In1k}) entering the UV formula (\ref{calC3res}) through (\ref{InkCP}).

\subsection{Kernels for the unitary minimal models: the ${\cal M}_{5,6}$ case}

The large-argument series of the kernel $G_\al(x)$ given in (\ref{Gsoral}) is obtained from the
Fourier representation (\ref{Galpha}) in the fundamental domain $0\leq \al < 2$ in $\al$.
Nevertheless, these series representations remain valid for arbitrary values of the parameter $\al$.
For integer values of the parameter $p$, the series (\ref{Gsoral}) can in fact be summed up
\cite{enjhep}, yielding an analytic expression valid for arbitrary values of the parameter $\al$.

Integer values of $p$, together with an appropriate twist (\ref{alz_choice}) in the NLIE (\ref{DDV}),
describe the massive integrable perturbation of the minimal model ${\cal M}_{p,p+1}$
by the perturbing field $\Phi_{1,3}$.

In this paper, we discuss the $p=5$ ${\cal M}_{5,6}$ case in detail. At this value of the coupling constant,
we therefore present the analytic forms of the kernels $G(x)$ and $G_\al(x)$, valid for arbitrary
values of the parameter $\al$. The computation was first carried out in \cite{enjhep} and led to
the following results. The function $G(x)$ takes the form:
\begin{equation}  \label{Gp5}
\begin{split}
G(x)&=\frac{d}{dx} \chi(x), \qquad \text{where}: \\
\chi(x)&=-\frac{i}{2 \pi} \, \log 
\frac{\cosh\left(\tfrac{2x+3 \, i \, \pi}{10} \right)\, \cosh\left(\tfrac{2x-i \, \pi}{10} \right)}{\cosh\left(\tfrac{2x-3 \,i \, \pi}{10} \right) \, \cosh\left(\tfrac{2x+i \, \pi}{10} \right)}, 
\end{split}
\end{equation}
while the analytic form of the kernel $G_\al(x)$ at $p=5$ is
\begin{equation}  \label{Galp5}
\begin{split}
G_\al(x)&=\frac{\tan (\tfrac{\pi \, \al }{2})}{2 \, \pi \, \sinh x}-\frac{e^{\left(\tfrac{\al}{5}-1\right)x}}{10 \, \pi \sinh x} \, 
\sum\limits_{k=0}^4 e^{\tfrac{2k}{5}x} \, \tan \left( \frac{\pi}{10}(2 \, k+\al)\right), \qquad \, \,\alpha \in \mathbb{R}.
\end{split}
\end{equation}
These kernels enter the NLIE (\ref{DDV}) and the linear problems (\ref{kinkmalpha}) and (\ref{kinkpalpha})
describing the finite-volume expectation values in the perturbed ${\cal M}_{5,6}$ CFT.

%%%%%%%%%%%%%%%%%%%%%%%%%%%%%%%%%%%%%%%%%%%%%%%%%%%%%%%%%%%%%%%%%%%%%

\section{Formulas for negative $m$} \label{appB}

As discussed in section \ref{8}, in order to describe all the three-point
coupling ratios of the ${\cal M}_{5,6}$ CFT that can be computed within the framework of
the fermionic basis \cite{Jimbo:2010jv}, it is also necessary to extend the
formulas (\ref{primVEV}) to negative values of $m$, while keeping
$0\leq \al$. In this appendix, we give the corresponding modifications of
(\ref{primVEV}) and (\ref{calC3res}) for this regime.

\begin{equation}  \label{primVEVminus}
\begin{split}
\frac{\langle  \Phi_{\alpha-2 \,m\, \tfrac{1-\nu}{\nu}}(0) \rangle}{\langle  \Phi_{\alpha}(0) \rangle}=
\mu^{-2 \, m \alpha-2 \, m^2\,(1-\tfrac{1}{\nu})}\, C_{-m}(\alpha) \, \underset{1 \leq j,k \leq m }{\mbox{det}} \, \Omega^{(-)}_{kj}(\alpha), \qquad m=1,2,\dots \\
\frac{\langle  \tilde{\Phi}_{\alpha-2 \,m\, \tfrac{1-\nu}{\nu}}(0) \rangle}{\langle  \tilde{\Phi}_{\alpha}(0) \rangle}=
\mu^{-2 \, m \alpha-2 \, m^2\,(1-\tfrac{1}{\nu})+2 \, m}\, \tilde{C}_{-m}(\alpha) \, \underset{1 \leq j,k \leq m }{\mbox{det}} \, \Omega^{(-)}_{kj}(\alpha), \qquad m=1,2,\dots
\end{split}
\end{equation}
where $C_{-m}(\alpha)$ is related to $C_m(\al)$ in (\ref{Cm}) by: 
\begin{equation} \label{Cmminus}
\begin{split}
C_{-m}(\alpha) \, C_m(\alpha-2 \, m\, \tfrac{1-\nu}{\nu})=\nu^{2 \,m }\,\prod\limits_{j=1}^{m} 
\tan^2\left(\tfrac{\pi}{2}\left(\al-\tfrac{j}{\nu}\right)\right), \qquad m=1,2,3,...
\end{split}
\end{equation}
The corresponding constant for the canonically normalized expectation values satisfies an analogous relation:
\begin{equation} \label{Cmminustilde}
\begin{split}
\tilde{C}_{-m}(\alpha) \, \tilde{C}_m(\alpha-2\, m\,  \tfrac{1-\nu}{\nu})=\nu^{2 \,m }\,\prod\limits_{j=1}^{m} 
\tan^2\left(\tfrac{\pi}{2}\left(\al-\tfrac{j}{\nu}\right)\right), \qquad m=1,2,3,...
\end{split}
\end{equation}
The elements of the matrix $\Omega^{(-)}_{kj}(\alpha)$ are expressed in terms of  
$\omega_{1-2k,2j-1}(\alpha)$ as: 
\begin{equation}  \label{OMminus}
\begin{split}
\Omega^{(-)}_{kj}(\alpha)=\omega_{1-2k,2j-1}(\alpha)-\frac{i}{\nu} \, \delta_{j,k}\, 
\cot\left[ \frac{\pi}{2 \nu} (1-2k+\nu \, \alpha)\right], \qquad j,k=1,...,m.
\end{split}
\end{equation}
Similarly to (\ref{UVexpansion}), the corresponding quantities
$\tilde{\omega}_{1-2k,2j-1}(\al)$ for $j,k>0$ admit an analogous UV expansion:
\begin{equation} \label{UVexpansion-}
\begin{split}
\tilde{\omega}_{1-2k,2j-1}(\alpha)=\left(\frac{2}{\ell}\right)^{2(k+j-1)-\frac{2 \alpha }{p+1}} \, 
\sum\limits_{n=1}^\infty \tilde{\omega}_{1-2k,2j-1|n}^{(\alpha)}\, \left(\frac{\ell}{2}\right)^{\frac{4 (n-1)}{p+1}}, \quad 0<j,k, \quad 0 < \al.
\end{split}
\end{equation}

For negative values of $m$, the three-point coupling formula (\ref{calC3rescan}) for the canonically normalized fields
should be modified as follows:
\begin{equation} \label{calC3resneg}
\begin{split}
\tilde{C}_L(\alpha,-m|1-\kappa,1+\kappa)&=  \tilde{V}_{-m}(\al|\nu) \,\, {\cal D}_{c|+}^{(-m)}(\al,\al_z(\kappa)|\nu) \, \,
{\cal D}_{I|-}^{(-m)}(\al,\al_z(\kappa)|\nu), \qquad m=1,2,...
\end{split}
\end{equation}
with
\begin{equation} \label{calC3resauxneg}
\begin{split}
\tilde{V}_{-m}(\al|\nu)&=  \left(\tfrac{i }{\pi \,\nu } \right)^m 
\left(\frac{\Pi(\nu)}{\pi} \right)^{   -2 \, m \, \nu \, (\alpha-1)-2 \, m^2\,(\nu-1) } 
 \tilde{C}_{-m}(\alpha), \qquad m=1,2,...
  \\
{\cal D}_{c|+}^{(-m)}(\al,\al_z(\kappa)|\nu)&=\underset{1 \leq s,j \leq m }{\mbox{det}} \! c_s^{(+(2j-1),\al)}, \qquad 
\qquad \qquad \qquad \qquad \qquad \, \,   m=1,2,... \\
 {\cal D}_{I|-}^{(-m)}(\al,\al_z(\kappa)|\nu)&=\underset{1 \leq n,k \leq m }{\mbox{det}} \! I_n^{(k)(-)},  
 \qquad \qquad \qquad \qquad \qquad \qquad \qquad  m=1,2,...
\end{split}
\end{equation}
where $\Delta_\al$, $\tilde{C}_{-m}(\alpha)$, and $\Pi(\nu)$ are defined in
(\ref{Dalfa}), (\ref{Cmminustilde}), and (\ref{muM}), respectively.
The function $\al_z(\kappa)$ is given by (\ref{alzkappa}).
The matrix elements $c_s^{(+(2j-1),\al)}$ are the coefficients of the asymptotic expansion
of the function ${\cal G}_{+(2j-1)}^{(\al)(+)}(x)$:
\begin{equation} \label{scGmasyneg}
\begin{split}
{\cal G}_{+(2j-1)}^{(\alpha)(+)}(x)\,\, & \stackrel{x \to -\infty}{=}e^{\tfrac{\alpha \,x}{p+1}}\, \sum\limits_{n=1}^\infty c_n^{(+(2j-1),\alpha)} \, 
e^{\tfrac{2 (n-1) x}{p+1}},
\end{split}
\end{equation}
which is defined as the solution of the linear integral equation: 
\begin{equation} \label{kinkmalphaneg}
\begin{split}
{\cal G}_{+(2j-1)}^{(\alpha)(+)}(x)
-\int\limits_{-\infty}^\infty \!\! dy \,
G_{\alpha}(x-y)\,
{\mathfrak m}_+(y)\,
{\cal G}_{+(2j-1)}^{(\alpha)(+)}(y)
=
e^{(2j-1)x},
\qquad j=1,2,\ldots
\end{split}
\end{equation}
The integral measure ${\mathfrak m}_+(x)={\mathfrak m}[Z_+(x)]$, is determined from (\ref{m}) 
applied to the ``$+$''-kink function solving the corresponding ``$+$''-kink equation (\ref{kinksolp}).

%2. resz
The matrix elements $I_n^{(k)(-)}$ in (\ref{calC3resneg}) are obtained from the constant term in the $\ell \to 0$ expansion of the corresponding integrals as follows:
\begin{equation} \label{InkCPneg}
\begin{split}
I_{n}^{(k)(-)}&=I_{n,0}^{(k)(-)}+I_{n,1}^{(k)(-)}, \\
I_{n,0}^{(k)(-)}&=\CP\limits_{\ell \to 0} \int\limits_{-\infty}^{\log\tfrac{2}{\ell}} dx \,\, e^{\left(1-2k+\tfrac{\al}{p+1}
+\tfrac{2 (n-1)}{p+1} \right)\, x} \, {\mathfrak m}_-(x),  \\
I_{n,1}^{(k)(-)}&=\CP\limits_{\ell \to 0} \int\limits_{-\infty}^{\log\tfrac{2}{\ell}} dx \,\, 
e^{\left(\tfrac{\al}{p+1}+\tfrac{2 (n-1)}{p+1} \right)\, x} \,
\left[ {\cal G}_{1-2k}^{(-\al)(-)}(x)-e^{(1-2k)x} \right]
({\mathfrak m}_-(x)-{\mathfrak m}_0^-).
\end{split}
\end{equation}
Here, the constant value ${\mathfrak m}_0^-$ is defined as the constant term in the
$x \to +\infty$ expansion of ${\mathfrak m}_-(x)$  and 
the symbolic operator $\CP\limits_{\ell \to 0}$ denotes the extraction of the constant term in the $\ell \to 0$ expansion of the corresponding integral. 
The function ${\cal G}_{1-2k}^{(-\alpha)(-)}(x)$ in (\ref{InkCPneg}) is the solution of the linear integral equation{\footnote{Here the kernel is the transpose of $G_\al(x)$, namely, $G_\al(-x)$.}}:
\begin{equation} \label{kinkpalphaneg}
\begin{split}
{\cal G}_{1-2k}^{(-\alpha)(-)}(x)
-\int\limits_{-\infty}^\infty \!\! dy \,
G_{\alpha}(y-x)\,
{\mathfrak m}_-(y)\,
{\cal G}_{1-2k}^{(-\alpha)(-)}(y)
=
e^{(1-2k)x},
\qquad k=1,2,\ldots
\end{split}
\end{equation}
Here, $\mm_-(x)=\mm[Z_-(x)]$ is the measure defined by (\ref{m}) in terms of the "-"-kink 
function (\ref{kinksolm}).

\section{The proper treatment of $\pm i \,0$ prescriptions} \label{appC}

In this appendix, we clarify the proper treatment of the $\pm i\,0$ prescriptions appearing
in the fundamental equations and formulas of the paper. This subtlety arises in every formula
containing the measure ${\mm}(x)$ defined in (\ref{m}). The prescription is essential because
the function ${\mm}(x)$ has an infinite number of poles located on the real axis, which must be
avoided by the integration contour. Without these singularities, the definition (\ref{m}) would
imply that $\mm(x)$ is a constant function equal to one, $\mm_0=1$. To illustrate the treatment
of this prescription in all possible cases arising in this paper, we consider a prototype integral
that covers all relevant cases.

A typical integral arising in this paper has the form
\begin{equation} \label{Iproto1}
\begin{split}
I^{(1)}_{proto}=&\int\limits_{-\infty}^\infty dx \,\, 
f(x) \,\left({\mathfrak m}(x)-{\mathfrak m}_{corr}(x) \right),
\end{split}
\end{equation}
where $f(x)$ and $\mm_{corr}(x)$ are arbitrary functions that are analytic, at least in a
neighborhood of the real axis, and have appropriate behaviour at infinity to ensure the
convergence of the integral $I^{(1)}_{proto}$. In this formula, $\mm(x)$ can denote any of the
measure functions arising in the paper. Namely, the notation $\mm(x)$ is used here in a more
general sense and can refer either to $\mm(x)$ in (\ref{m}) or to the kink measures
$\mm_\pm(x)$. We also note that $\mm_{corr}(x)$ may be zero.

From (\ref{m}), it is also clear that the correct implementation of the $\pm i\,0$ prescriptions
in $\mm(x)$ requires the replacement
\[
\mm(x) \;\to\; {\cal L}_+[Z(x+i\,0)] + {\cal L}_-[Z(x-i\,0)],
\]
with the definition of ${\cal L}_\pm$ given in (\ref{m}).
Consequently, whenever the prototype integral $I^{(1)}_{proto}$ (\ref{Iproto1})
is used in a concrete formula, it should be understood as follows:
\begin{equation} \label{protoIint1}
\begin{split}
I^{(1)}_{proto} &=\int\limits_{-\infty}^\infty dx \,\, 
f(x) \,\big({\mathfrak m}(x)-{\mathfrak m}_{corr}(x)\big) \\
&=\int\limits_{-\infty}^\infty dx \,\, 
f(x) \,\bigg({\cal L}_+[Z(x+i\, 0)]-{\cal L}_{+,corr}(x+i\, 0)
\bigg) \\
&\quad+\int\limits_{-\infty}^\infty dx \,\, 
f(x) \,\bigg({\cal L}_-[Z(x-i\, 0)]-{\cal L}_{-,corr}(x-i\, 0) \bigg) \\
&=\int\limits_{-\infty}^\infty dx \,\, 
f(x+i \, \eta) \,\bigg({\cal L}_+[Z(x+i\, \eta)]-{\cal L}_{+,corr}(x+i \, \eta) \bigg) \\
&\quad+\int\limits_{-\infty}^\infty dx \,\, 
f(x-i \, \eta) \,\bigg({\cal L}_-[Z(x-i\, \eta)]-{\cal L}_{-,corr}(x-i\, \eta) \bigg),
\end{split}
\end{equation}
where $0<\eta$ is a small contour deformation parameter, and the analytic functions
${\cal L}_{\pm,corr}(x)$ are chosen such that
\begin{equation}
{\cal L}_{+,corr}(x)+{\cal L}_{-,corr}(x)=\mm_{corr}(x), 
\end{equation}
and each integral in (\ref{protoIint1}) is convergent.
If $\mm_\pm$ appears in place of $\mm$ in (\ref{Iproto1}), then $Z$ should likewise be replaced
by $Z_\pm$ in (\ref{protoIint1}).

To make the prescription above more explicit, we now specify the choice of the corresponding
counterterms. In all formulas of the paper, except (\ref{In0k}) and (\ref{In1k}),
$\mm_{corr}(x)=0$, and hence the corresponding ${\cal L}_{\pm,corr}(x)$ functions also vanish.
This is the trivial case. For the integrals (\ref{In0k}) and (\ref{In1k}), $\mm(x)$ is replaced by
$\mm_{+}(x)$ and $\mm_{corr}(x)$ has the form:
\begin{equation} \label{mcorr1}
\begin{split}
\mm_{corr}(x)=\sum\limits_{s=-1}^{n_{max}} {\mathfrak m}^+_s \,S^{reg}_s(x) \, e^{\tfrac{2 s}{p+1} \,x},
\end{split}
\end{equation}
where the coefficients ${\mathfrak m}^+_s$ are defined in (\ref{masympts}),
and $n_{max}$ is an appropriate integer cutoff chosen to ensure the convergence of the integral
at $-\infty$. The functions $S^{reg}_s(x)$ are analytical in a suitable neighbourhood of the real axis, 
and are introduced in (\ref{mcorr1}) to ensure the convergence of the integral at $+\infty.$ 
The concrete values and functional forms{\footnote{In most cases, simply $S^{reg}_s(x)=1.$}} 
being relevant to the specific integrals can be read off from 
(\ref{In0k}) and (\ref{In1k}). We now determine the corresponding
${\cal L}_{\pm,corr}(x)$ functions entering (\ref{protoIint1}). 
The proper implementation of the $\pm i\,0$ prescriptions in $\mm_\pm(x)$ requires the replacement
\[
\mm_\pm(x) \;\to\; {\cal L}_+[Z_\pm(x+i\,0)] + {\cal L}_-[Z_\pm(x-i\,0)].
\]
The corresponding plateau expansions of the functions ${\cal L}_\pm[Z_\pm(x)]$ are given by
\begin{equation} \label{calLsor}
\begin{split}
{\cal L}_\sigma[Z_\pm(x)] &\stackrel{x \to \mp \infty}{=} 
\sum\limits_{n=-1}^\infty {\cal L}^{(\pm)}_{\sigma,n} \, e^{\pm \tfrac{2 \, n \, x}{p+1}}, \qquad \sigma \in \{\pm \}, 
\end{split}
\end{equation}
where the coefficients can be expressed straightforwardly in terms of the coefficients $c_s$ and
$\tilde{c}_s$ of (\ref{kinkplat}) using the definitions in (\ref{m}).

The functions ${\cal L}_{\pm,corr}(x)$ corresponding to $\mm_{corr}(x)$ given in (\ref{mcorr1}) are then
\begin{equation} \label{mcorrsor}
\begin{split}
{\cal L}_{\pm,corr}(x) &= 
\sum\limits_{n=-1}^{n_{max}} {\cal L}^{(+)}_{\pm,n} \, e^{ \tfrac{2 \, n \, x}{p+1}}\, S^{reg}_n(x). 
\end{split}
\end{equation}

Finally, we note that, for the concrete integrals arising in the formulas of the paper,
the maximal admissible value of $\eta$ is constrained by the singularity structure of the kernel
$G_\alpha(x)$ (\ref{Galpha}). Typically, $\eta$ should be chosen smaller than half the distance
between the real axis and the nearest singularity of $G_\alpha(x)$.

\section{Numerical validation of the results of section \ref{8}} \label{appD}

In this appendix we collect the numerical data supporting the results (\ref{CYMM})-(\ref{CESSS}) of the  
integrable formulation 
of three-point coupling ratios in the ${\cal M}_{5,6}$ CFT with A-type modular invariant partition function. 
Two twisted kink NLIE solutions 
are important to formulate the results. Namely, the "+"- (\ref{kinksolp}) and "-"-kink solutions (\ref{kinksolm}) with 
twist parameters $\al_z=\tfrac{2 \pi}{5},$ and $\al_z=\tfrac{3 \pi}{5}.$ The $\al_z=\tfrac{2 \pi}{5}$ solution describes the 
state with conformal weights: $(\tfrac{1}{40},\tfrac{1}{40})$  while the $\al_z=\tfrac{3 \pi}{5}$ twist value corresponds to the 
state with conformal weights: $(\tfrac{1}{15},\tfrac{1}{15}).$

As a first step, we provide the constants appearing in the large-argument expansions of the corresponding kink functions in the plateau regime (\ref{kinkplat}). These constants are important in determining the asymptotic behaviour of the measures $\mm_\pm(x)$ in their respective plateau regimes (\ref{masympts}), which is necessary for the computation of the integrals (\ref{In0k}) and (\ref{In1k}). As follows from (\ref{calC3resaux}), these integrals constitute the fundamental building blocks of the formulas (\ref{calC3res}) and (\ref{calC3rescan}) for the three-point couplings in complex Liouville CFT. The latter, in turn, provide the basis for obtaining the three-point couplings in the ${\cal M}_{5,6}$ CFT under investigation. The numerical values of the required coefficients are collected in Tables \ref{ct1}--\ref{ct12}.

%%%%%%%%%%%%%%%%%%%%%%%%Through (\ref{calC3resaux}), these integrals are the fundamental building blocks of the quantities constituting the final formula (\ref{calC3res}) or (\ref{calC3rescan}) for the three-point couplings in the Potts CFT under study.

\begin{table}[h]
\begin{center}
\begin{tabular}{|c|c|}
\hline
$n$ & $ c_n$    \tabularnewline
 \hline
 $0$  & $\frac{2\pi}{3}$     \\
 \hline
$1$  & $-0.55517522967831945933835414029692215$     \\
 \hline
$2$  & $-0.49968848225747864982004015888962158$     \\
\hline
$3$  & $-0.33333333333333333333297205320226388$     \\
 \hline
$4$  & $-0.16219327504306338312591900232448229$     \\
 \hline
\end{tabular}
\bigskip
\caption{Numerical data for the "-"-kink coefficients $c_n$ with $n=0,1,2,3,4$, 
corresponding to the parameter choice $(p,\al_z)=(5,2 \pi/5).$ Here, $c_0$ 
is an 
alternative notation for $z_0$ 
in (\ref{kinkplat}).
}
\label{ct1}
\end{center}
\end{table}
\normalsize

\begin{table}[h]
\begin{center}
\begin{tabular}{|c|c|}
\hline
$n$ & $ \tilde{c}_n$    \tabularnewline
 \hline
 $0$  & $\frac{2\pi}{3}$     \\
 \hline
$1$  & $-0.277587614839159729669177070148428238$     \\
 \hline
$2$  & $0.0667314869535339841427357657448731544$     \\
\hline
$3$  & $0.333333333333333333333333333722915363$     \\
 \hline
$4$  & $0.359884595611465422825843475082462228$     \\
 \hline
\end{tabular}
\bigskip
\caption{Numerical data for the "+"-kink coefficients $\tilde{c}_n$ with $n=0,1,2,3,4$, 
corresponding to the parameter choice $(p,\al_z)=(5,2 \pi/5).$ Here, $\tilde{c}_0$ 
is an 
alternative notation for $z_0$ 
in (\ref{kinkplat}).
}
\label{ct2}
\end{center}
\end{table}
\normalsize

\begin{table}[h]
\begin{center}
\begin{tabular}{|c|c|}
\hline
$n$ & $ c_n$    \tabularnewline
\hline
 $0$  & $\pi$     \\
 \hline
 $1$  & $-0.69947695825193560054929275626457595$     \\
 \hline
$2$  & $-0.55394093107276613039524809850230205$     \\
 \hline
$3$  & $-0.33333333333333333333307276269000395$     \\
 \hline
$4$  & $-0.14852340229712700123073604650074867$     \\
 \hline
\end{tabular}
\bigskip
\caption{Numerical data for the "-"-kink coefficients $c_n$ with $n=0,1,2,3,4$, 
corresponding to the parameter choice $(p,\al_z)=(5,3 \pi/5).$ Here, $c_0$ 
is an 
alternative notation for $z_0$ 
in (\ref{kinkplat}).
}
\label{ct3}
\end{center}
\end{table}
\normalsize

\begin{table}[h]
\begin{center}
\begin{tabular}{|c|c|}
\hline
$n$ & $ \tilde{c}_n$    \tabularnewline
\hline
 $0$  & $\pi$     \\
 \hline
 $1$  & $-0.69947695825193560054929275626452481$     \\
 \hline
$2$  & $-0.27146191083425406316802679313962732$     \\
 \hline
$3$  & $0.33333333333333333333333256616406306$     \\
 \hline
$4$  & $0.65152108480422087891568178974102108$     \\
 \hline
\end{tabular}
\bigskip
\caption{Numerical data for the "+"-kink coefficients $\tilde{c}_n$ with $n=0,1,2,3,4$,
corresponding to the parameter choice $(p,\al_z)=(5,3 \pi/5).$ Here, $\tilde{c}_0$ is an 
alternative notation for  $z_0$ 
in (\ref{kinkplat}).
}
\label{ct4}
\end{center}
\end{table}
\normalsize

\begin{table}[h]
\begin{center}
\begin{tabular}{|c|c|}
\hline
$n$ & $ {\cal L}^{(+)}_{+,n}$    \tabularnewline
\hline
 $-1$  & $1.4296396588947006800004947963765836 \, i$     \\
 \hline
 $0$  & $1/2-0.55483273470204076622167152686285764 \, i$     \\
 \hline
$1$  & $0.83832664651624586972386426057289452 \, i$     \\
 \hline
$2$  & $0.69662836706936464549682232780973725 \, i$     \\
 \hline
$3$  & $0.62582963050763408244769605605689615 \, i$     \\
 \hline
$4$  & $0.62400251307801979984679827125639961 \, i$     \\
 \hline
\end{tabular}
\bigskip
\caption{Numerical data for the measure coefficients ${\cal L}^{(+)}_{+,n}$ with $n=-1,0,1,\dots,4$,
corresponding to the parameter choice $(p,\al_z)=(5,3 \pi/5).$
}
\label{ct5}
\end{center}
\end{table}
\normalsize

\begin{table}[h]
\begin{center}
\begin{tabular}{|c|c|}
\hline
$n$ & $ {\cal L}^{(+)}_{-,n}$    \tabularnewline
\hline
 $-1$  & $-1.4296396588947006800004947963765836 \, i$     \\
 \hline
 $0$  & $1/2+0.55483273470204076622167152686285764 \, i$     \\
 \hline
$1$  & $-0.83832664651624586972386426057289452 \, i$     \\
 \hline
$2$  & $-0.69662836706936464549682232780973725 \, i$     \\
 \hline
$3$  & $-0.62582963050763408244769605605689615 \, i$     \\
 \hline
$4$  & $-0.62400251307801979984679827125639961 \, i$     \\
 \hline
\end{tabular}
\bigskip
\caption{Numerical data for the measure coefficients ${\cal L}^{(+)}_{-,n}$ with $n=-1,0,1,\dots,4$,
corresponding to the parameter choice $(p,\al_z)=(5,3 \pi/5).$
}
\label{ct6}
\end{center}
\end{table}
\normalsize

\begin{table}[h]
\begin{center}
\begin{tabular}{|c|c|}
\hline
$n$ & $ {\cal L}^{(-)}_{+,n}$    \tabularnewline
\hline
 $-1$  & $1.4296396588947006800004947963764791 \, i$     \\
 \hline
 $0$  & $1/2-1.13218300389166653073082030738732144 \, i$     \\
 \hline
$1$  & $0.15703679508806049867871875166982592 \, i$     \\
 \hline
$2$  & $0.019288879883755785719207344439228226 \, i$     \\
 \hline
$3$  & $-0.027104028897243830135940884344386977 \, i$     \\
 \hline
$4$  & $-0.024166025775440605322939149559082282 \, i$     \\
 \hline
\end{tabular}
\bigskip
\caption{Numerical data for the measure coefficients ${\cal L}^{(-)}_{+,n}$ with $n=-1,0,1,\dots,4$,
corresponding to the parameter choice $(p,\al_z)=(5,3 \pi/5).$
}
\label{ct7}
\end{center}
\end{table}
\normalsize

\begin{table}[h]
\begin{center}
\begin{tabular}{|c|c|}
\hline
$n$ & $ {\cal L}^{(-)}_{-,n}$    \tabularnewline
\hline
 $-1$  & $-1.4296396588947006800004947963764791 \, i$     \\
 \hline
 $0$  & $1/2+1.13218300389166653073082030738732144 \, i$     \\
 \hline
$1$  & $-0.15703679508806049867871875166982592 \, i$     \\
 \hline
$2$  & $-0.019288879883755785719207344439228226 \, i$     \\
 \hline
$3$  & $0.027104028897243830135940884344386977 \, i$     \\
 \hline
$4$  & $0.024166025775440605322939149559082282 \, i$     \\
 \hline
\end{tabular}
\bigskip
\caption{Numerical data for the measure coefficients ${\cal L}^{(-)}_{-,n}$ with $n=-1,0,1,\dots,4$,
corresponding to the parameter choice $(p,\al_z)=(5,3 \pi/5).$
}
\label{ct8}
\end{center}
\end{table}
\normalsize

\begin{table}[h]
\begin{center}
\begin{tabular}{|c|c|}
\hline
$n$ & $ {\cal L}^{(+)}_{+,n}$    \tabularnewline
\hline
 $-1$  & $0$     \\
 \hline
 $0$  & $1/2 + 0.86602540378443864676372317075293618 \, i$     \\
 \hline
$1$  & $-0.27758761483915972966917707013467249 \, i$     \\
 \hline
$2$  & $0.13346297390706796828685384876187373 \, i$     \\
 \hline
$3$  & $0.28342454331397825004089398775513302 \, i$     \\
 \hline
$4$  & $0.22104425721400198964011204032420933 \, i$     \\
 \hline
\end{tabular}
\bigskip
\caption{Numerical data for the measure coefficients ${\cal L}^{(+)}_{+,n}$ with $n=-1,0,1,\dots,4$,
corresponding to the parameter choice $(p,\al_z)=(5,2 \pi/5).$
}
\label{ct9}
\end{center}
\end{table}
\normalsize

\begin{table}[h]
\begin{center}
\begin{tabular}{|c|c|}
\hline
$n$ & $ {\cal L}^{(+)}_{-,n}$    \tabularnewline
\hline
 $-1$  & $0$     \\
 \hline
 $0$  & $1/2 - 0.86602540378443864676372317075293618 \, i$     \\
 \hline
$1$  & $0.27758761483915972966917707013467249 \, i$     \\
 \hline
$2$  & $-0.13346297390706796828685384876187373 \, i$     \\
 \hline
$3$  & $-0.28342454331397825004089398775513302 \, i$     \\
 \hline
$4$  & $-0.22104425721400198964011204032420933 \, i$     \\
 \hline
\end{tabular}
\bigskip
\caption{Numerical data for the measure coefficients ${\cal L}^{(+)}_{-,n}$ with $n=-1,0,1,\dots,4$,
corresponding to the parameter choice $(p,\al_z)=(5,2 \pi/5).$
}
\label{ct10}
\end{center}
\end{table}
\normalsize

\begin{table}[h]
\begin{center}
\begin{tabular}{|c|c|}
\hline
$n$ & $ {\cal L}^{(-)}_{+,n}$    \tabularnewline
\hline
 $-1$  & $0$     \\
 \hline
 $0$  & $1/2 + 0.86602540378443864676372317075293618 \, i$     \\
 \hline
$1$  & $-0.55517522967831945933835414029810204 \, i$     \\
 \hline
$2$  & $-0.23276253444334271324958249396210006 \, i$     \\
 \hline
$3$  & $0.0045664233303691607435308947284487277 \, i$     \\
 \hline
$4$  & $0.064955375089410055675320526847924593 \, i$     \\
 \hline
\end{tabular}
\bigskip
\caption{Numerical data for the measure coefficients ${\cal L}^{(-)}_{+,n}$ with $n=-1,0,1,\dots,4$,
corresponding to the parameter choice $(p,\al_z)=(5,2 \pi/5).$
}
\label{ct11}
\end{center}
\end{table}
\normalsize

\begin{table}[h]
\begin{center}
\begin{tabular}{|c|c|}
\hline
$n$ & $ {\cal L}^{(-)}_{-,n}$    \tabularnewline
\hline
 $-1$  & $0$     \\
 \hline
 $0$  & $1/2 - 0.86602540378443864676372317075293618 \, i$     \\
 \hline
$1$  & $0.55517522967831945933835414029810204 \, i$     \\
 \hline
$2$  & $0.23276253444334271324958249396210006 \, i$     \\
 \hline
$3$  & $-0.0045664233303691607435308947284487277 \, i$     \\
 \hline
$4$  & $-0.064955375089410055675320526847924593 \, i$     \\
 \hline
\end{tabular}
\bigskip
\caption{Numerical data for the measure coefficients ${\cal L}^{(-)}_{-,n}$ with $n=-1,0,1,\dots,4$,
corresponding to the parameter choice $(p,\al_z)=(5,2 \pi/5).$
}
\label{ct12}
\end{center}
\end{table}
\normalsize

In order to validate the integrability based formulas  (\ref{CYMM})-(\ref{CESSS}) numerically, we provide the numerical 
values of their basic building blocks. The definition of building blocks are described in sections \ref{4} and \ref{8} 
and their  numerical values are collected in the following tables, such that in the second line of each table 
the numerical deviation from the exact values given in (\ref{OPEsetvalues}) are also presented.  
The numerical values of the building blocks of the three-pont coupling ratio formulas (\ref{CYMM})-(\ref{CESSS}) 
%$C^Y_{MM}$
 are presented in tables \ref{CYMM_table}-\ref{CESSS_table}.

\begin{table}[h]
\begin{center}
\begin{tabular}{|c|c|}
\hline
$C^Y_{MM}$ & $ 1/(12 \cdot 2^{\frac{1}{6}})$    \tabularnewline
\hline
 $|C^Y_{MM,exact}-C^Y_{MM,numerical}|$  & $7.7527 \cdot 10^{-39}$     \\
\hline
 $\tilde{V}_1(0|\tfrac{1}{6})$  & $-0.39839963840364193190761492828391447$     \\
 \hline
 ${\cal D}_{c|-}^{(1)}(0,\tfrac{2 \, \pi}{5}|\tfrac{1}{6})$  & $0.18505840989277315311278471343228549$     \\
 \hline
${\cal D}_{I|+}^{(1)}(0,\tfrac{2 \, \pi}{5}|\tfrac{1}{6})$  & $-1.0069764786291217089350603089899764$     \\
 \hline
$c_1^{(-1,0)}$  & $0.18505840989277315311278471343228549$     \\
\hline
$I_{1,0}^{(1)}$  & $-1.6596272662403100106143648672809888$     \\
 \hline
$I_{1,1}^{(1)}$  & $0.65265078761118830167930455829101234$     \\
 \hline
\end{tabular}
\bigskip
\caption{Numerical data for the building blocks of the three-point coupling $C^Y_{MM}$ given in (\ref{CYMM}). 
}
\label{CYMM_table}
\end{center}
\end{table}
\normalsize

\newpage{}

\begin{table}[h]
\begin{center}
\begin{tabular}{|c|c|}
\hline
$C^Y_{SS}$ & $ \sqrt{2}/6$    \tabularnewline
\hline
 $|C^Y_{SS,exact}-C^Y_{SS,numerical}|$  & $6.1276617705961893349035021952860281 \cdot 10^{-24}$     \\
\hline
 $\tilde{V}_1(0|\tfrac{1}{6})$  & $-0.39839963840364193190761492828391447$     \\
 \hline
 $ {\cal D}_{c|-}^{(1)}(0,\tfrac{3 \, \pi}{5}|\tfrac{1}{6}) $  & $0.23315898608397853351643091875484143$     \\
 \hline
${\cal D}_{I|+}^{(1)}(0,\tfrac{3 \, \pi}{5}|\tfrac{1}{6})$  & $-2.5374217243476906674941688720234089$     \\
 \hline
$c_1^{(-1,0)}$  & $0.23315898608397853351643091875484143$     \\
\hline
$I_{1,0}^{(1)}$  & $-4.8182212145519385768240118863836737$     \\
 \hline
$I_{1,1}^{(1)}$  & $2.2807994902042479093298430143602648$     \\
 \hline
\end{tabular}
\bigskip
\caption{Numerical data for the building blocks of the three-point coupling $C^Y_{SS}$ given in (\ref{CYSS}). 
}
\label{CYSS_table}
\end{center}
\end{table}
\normalsize

%%%%%%%%%%%%%%%%%%%%%%%%%%%%%%%%%%%%%%%%%%%%%%%%%%%%%%%%

\begin{table}[h]
\begin{center}
\begin{tabular}{|c|c|}
\hline
$C^U_{SS}$ & $ 1/2106$    \tabularnewline
\hline
 $|C^U_{SS,exact}-C^U_{SS,numerical}|$  & $6.6179775674955444897121081012852916 \cdot 10^{-27}$     \\
\hline
 $\tilde{V}_2(0|\tfrac{1}{6})$  & $0.0031956523388562024643541300775782132$     \\
 \hline
 $ {\cal D}_{c|-}^{(2)}(0,\tfrac{3 \, \pi}{5}|\tfrac{1}{6}) $  & $0.035420163218424592830340270088419264$     \\
 \hline
${\cal D}_{I|+}^{(2)}(0,\tfrac{3 \, \pi}{5}|\tfrac{1}{6})$  & $4.1949959854544013905885419783837918$     \\
 \hline
$c_1^{(-1,0)}$  & $0.23315898608397853351643091875484143$     \\
\hline
$c_1^{(-3,0)}$  & $-0.085825154506590845872209127484541918$     \\
\hline
$c_2^{(-1,0)}$  & $0.36929395404851075359683206568419590$     \\
\hline
$c_2^{(-3,0)}$  & $0.015978164154991970076964071066681908$     \\
\hline
$I_{1}^{(1)}$  & $-2.5374217243476906674941688720234089$     \\
 \hline
$I_{2}^{(1)}$  & $-1.9695097651399038179975370095925666$     \\
 \hline
$I_{1}^{(2)}$  & $0.93401766407614795960001562415391779$     \\
 \hline
$I_{2}^{(2)}$  & $-0.92828048748924133549868860902000910$     \\
 \hline
\end{tabular}
\bigskip
\caption{Numerical data for the building blocks of the three-point coupling $C^U_{SS}$ given in (\ref{CUSS}). 
}
\label{CUSS_table}
\end{center}
\end{table}
\normalsize

%%%%%%%%%%%%%%%%%%%%%%%%%%%%%%%%%%%%%%%%%%%%%%%%%%%%%%%%%%%%%%%%%%%%%%%%%%%%%%%%%%%%%%%

\begin{table}[h]
\begin{center}
\begin{tabular}{|c|c|}
\hline
$\frac{C^P_{MM}}{C^S_{MM}}$ & $ 3 \cdot 2^{\frac{1}{6}}/224$    \tabularnewline
\hline
 $\big{|}\frac{C^P_{MM,exact}}{C^S_{MM,exact}}-\frac{C^P_{MM,numerical}}{C^S_{MM,numerical}}\big{|}$  & $1.628031 \cdot 10^{-39}$     \\
\hline
 $\tilde{V}_1(4|\tfrac{1}{6})$  & $0.14091902964636762219315318340677254$     \\
 \hline
 $ {\cal D}_{c|-}^{(1)}(4,\tfrac{2 \, \pi}{5}|\tfrac{1}{6}) $  & $-0.070008759677752262428784562535501609$     \\
 \hline
${\cal D}_{I|+}^{(1)}(4,\tfrac{2 \, \pi}{5}|\tfrac{1}{6})$  & $-1.5237821255319983970884525343319706$     \\
 \hline
$c_1^{(-1,4)}$  & $-0.070008759677752262428784562535501609$     \\
\hline
$I_{1,0}^{(1)}$  & $-2.0976116954652072143332153526119728$     \\
 \hline
$I_{1,1}^{(1)}$  & $0.57382956993320881724476281828000217$     \\
 \hline
\end{tabular}
\bigskip
\caption{Numerical data for the building blocks of the three-point coupling $\frac{C^P_{MM}}{C^S_{MM}}$ given in (\ref{CPSMM}). 
}
\label{CPSMM_table}
\end{center}
\end{table}
\normalsize

%%%%%%%%%%%%%%%%%%%%%%%%%%%%%%%%%%%%%%%%%%%%%%%%%%%%%%%%%%%%%%%%%%%%%%%%%%%%%%%%%%%%%%%%%%%%%%%%%%%%%%%

\begin{table}[h]
\begin{center}
\begin{tabular}{|c|c|}
\hline
$\frac{C^P_{SS}}{C^S_{SS}}$ & $\sqrt{2}/42$      \tabularnewline
\hline
 $\big{|}\frac{C^P_{SS,exact}}{C^S_{SS,exact}}-\frac{C^P_{SS,numerical}}{C^S_{SS,numerical}}\big{|}$  & $8.7538021147596236075896386276553505 \cdot 10^{-25}$     \\
\hline
 $\tilde{V}_1(4|\tfrac{1}{6})$  & $0.14091902964636762219315318340677254$     \\
 \hline
 $ {\cal D}_{c|-}^{(1)}(4,\tfrac{3 \, \pi}{5}|\tfrac{1}{6}) $  & $-0.14817597167927040939346474220735442$     \\
 \hline
${\cal D}_{I|+}^{(1)}(4,\tfrac{3 \, \pi}{5}|\tfrac{1}{6})$  & $-1.6125688993598888288298041413562034$     \\
 \hline
$c_1^{(-1,4)}$  & $-0.14817597167927040939346474220735442$     \\
\hline
$I_{1,0}^{(1)}$  & $-3.0085293842981495728379223937202805$     \\
 \hline
$I_{1,1}^{(1)}$  & $1.3959604849382607440081182523640770$     \\
 \hline
\end{tabular}
\bigskip
\caption{Numerical data for the building blocks of the three-point coupling $\frac{C^P_{SS}}{C^S_{SS}}$ given in (\ref{CPSSS}). 
}
\label{CPSSS_table}
\end{center}
\end{table}
\normalsize

%%%%%%%%%%%%%%%%%%%%%%%%%%%%%%%%%%%%%%%%%%%%%%%%%%%%%%%%%%%%%%%%%%%%%%%%%%%%%%%%%%%%%%

\begin{table}[h]
\begin{center}
\begin{tabular}{|c|c|}
\hline
$\frac{C^E_{SS}}{C^S_{SS}}$ & $ 1/\sqrt{2}$    \tabularnewline
\hline
 $\big{|}\frac{C^E_{SS,exact}}{C^S_{SS,exact}}-\frac{C^E_{SS,numerical}}{C^S_{SS,numerical}}\big{|}$  & $2.1464620264880533844075602508931572 \cdot 10^{-23}$     \\
\hline
 $\tilde{V}_{-1}(4|\tfrac{1}{6})$  & $-0.38148070633920869143354862603216723$     \\
 \hline
 $ {\cal D}_{c|+}^{(-1)}(4,\tfrac{3 \, \pi}{5}|\tfrac{1}{6}) $ 
 %\textbf{ez itt ugyanaz, mint siman az egyutthato, szukseges egy kulon sor neki?}
 & $-0.41270142095351009678163744585050302$     \\
 \hline
${\cal D}_{I|-}^{(-1)}(4,\tfrac{3 \, \pi}{5}|\tfrac{1}{6})$  & $4.4913454496642095611779291697145092$     \\
 \hline
$c_1^{(+1,4)}$  & $-0.41270142095351009678163744585050302$     \\
\hline
$I_{1,0}^{(1)(-)}$  & $4.0822446049869231992331421124046236$     \\
 \hline
$I_{1,1}^{(1)(-)}$  & $0.40910084467728636194478705730988557$     \\
 \hline
\end{tabular}
\bigskip
\caption{Numerical data for the building blocks of the three-point coupling $\frac{C^E_{SS}}{C^S_{SS}}$ given in (\ref{CESSS}). 
}
\label{CESSS_table}
\end{center}
\end{table}
\normalsize

\newpage
%%%%%%%%%%%%%%%%%%%%%%%%%%%%%%%%%%%%%%%%%%%%%%%%%%%%%%%%%%%%%%%%%%%%%%%%%%%%%%%%%%%%%%%%%%%%%%%%%%%%%%%%%%%%%%%%%%%%%%%%%%%%%
%%%%%%%%%%%%%%%%%%%%%%%%%%%%%%%%%%%%%%%%%%%%%%%

\clearpage

%%%%%%%%%%%%%%%%%%%%%%%%%%%%%%%%%%%%%%%%%%%%%%%%%%%%%%%%%%%%%%%%%%%%%%%%%%%%%%%%%%

%%%%%%%%%%
%%%%%%
%%%%%%%%%%%
%%%%%%%
%%%%%%%
%%%%%%%%

%%%%%%%%%%%%%%%%%%%%%%%%%%%%%%%%%%%%%%%%%%%%%%%%%%%%%%%%%%%%%%%%%%%%%%%%%%%%%%%%%%%%%%%%%%%
%%%%%%%%%%%%%%%%%%%%%%%%%%%%%%%%%%%%%%%%%%%%%%%%%%%%%%%%%%%%%%%%%%%%%%%%%%%%%%%%%%%%%%%%%%%
%%%%%%%%%%%%%%%%%%%%%%%%%%%%%%%%%%%%%%%%%%%%%%%%%%%%%%%%%%%%%%%%%%%%%%%%%%%%%%%%%%%%%%%%%%%

%%%%%%%%%%%%%%%%%%%%%%%%%%%%%%%%%%%%%%%%%%%%%%%%%%%%%%%%%%%%%%%%%%%%%%%%%%%%%%%%%%%%%%%%%%%
%%%%%%%%%%%%%%%%%%%%%%%%%%%%%%%%%%%%%%%%%%%%%%%%%%%%%%%%%%%%%%%%%%%%%%%%%%%%%%%%%%%%%%%%%%%
%%%%%%%%%%%%%%%%%%%%%%%%%%%%%%%%%%%%%%%%%%%%%%%%%%%%%%%%%%%%%%%%%%%%%%%%%%%%%%%%%%%%%%%%%%%

\newpage

\providecommand{\href}[2]{#2}\begingroup\raggedright\endgroup

\end{document}